\documentclass[aps,prl,reprint,superscriptaddress,longbibliography]{revtex4-2}
\usepackage[T1]{fontenc}
\usepackage{amsmath,amssymb,amsthm,mathrsfs}
\usepackage{mathtools,booktabs,tikz,microtype}
\usepackage{xcolor}
\definecolor{apsblue}{rgb}{0.18, 0.19, 0.57}
\usepackage[colorlinks=true,allcolors=apsblue, breaklinks=true]{hyperref}
\usepackage{graphicx}
\usepackage{subcaption}

\makeatletter
\DeclareFontFamily{OMX}{MnSymbolE}{}
\DeclareSymbolFont{MnLargeSymbols}{OMX}{MnSymbolE}{m}{n}
\SetSymbolFont{MnLargeSymbols}{bold}{OMX}{MnSymbolE}{b}{n}
\DeclareFontShape{OMX}{MnSymbolE}{m}{n}{
    <-6>  MnSymbolE5
   <6-7>  MnSymbolE6
   <7-8>  MnSymbolE7
   <8-9>  MnSymbolE8
   <9-10> MnSymbolE9
  <10-12> MnSymbolE10
  <12->   MnSymbolE12
}{}
\DeclareFontShape{OMX}{MnSymbolE}{b}{n}{
    <-6>  MnSymbolE-Bold5
   <6-7>  MnSymbolE-Bold6
   <7-8>  MnSymbolE-Bold7
   <8-9>  MnSymbolE-Bold8
   <9-10> MnSymbolE-Bold9
  <10-12> MnSymbolE-Bold10
  <12->   MnSymbolE-Bold12
}{}

\let\llangle\@undefined
\let\rrangle\@undefined
\DeclareMathDelimiter{\llangle}{\mathopen}%
                     {MnLargeSymbols}{'164}{MnLargeSymbols}{'164}
\DeclareMathDelimiter{\rrangle}{\mathclose}%
                     {MnLargeSymbols}{'171}{MnLargeSymbols}{'171}
\makeatother

\begin{document}
\title{Giant Graviton Four-Point Function at Strong Coupling:\\ Emergence of Geometry from Resummation of CFT Data}
\author{Qi Chen}
\affiliation{Kavli Institute for Theoretical Sciences, University of
Chinese Academy of Sciences, Beijing 100190, China}
\author{Zhongjie Huang}
\affiliation{Kavli Institute for Theoretical Sciences, University of
Chinese Academy of Sciences, Beijing 100190, China}
\author{Yunfeng Jiang}
\affiliation{School of physics \& Shing-Tung Yau Center, Southeast University, Nanjing, China}
\author{Xinan Zhou}
%\email{xinan.zhou@ucas.ac.cn}
\affiliation{Kavli Institute for Theoretical Sciences, University of
Chinese Academy of Sciences, Beijing 100190, China}
\date[]{} 
\begin{abstract}
We compute the four-point function of maximal giant graviton operators in four-dimensional $\mathcal{N}=4$ super Yang-Mills theory at large $N$ and infinite 't Hooft coupling. The correlator is a sum over three channels. Each channel is given by the exponential of an infinite sum of exchange Witten diagrams, which organize into short superconformal blocks with protected coefficients. We perform this sum exactly and obtain the correlator in closed form in terms of elliptic integrals. Remarkably, a hidden ten-dimensional geometric structure emerges from this resummation of CFT data. We show that the correlator can be recast into an integral over two four-spheres associated with the giant graviton worldvolumes. At large separations, our result exhibits the expected exponential falloff, while at short distances it precisely reproduces the interaction between D3-branes at angles in flat space.

\end{abstract}

\maketitle

\section{Introduction}
Despite numerous successes in the planar limit, going beyond planarity in four-dimensional $\mathcal{N}=4$ super Yang-Mills (SYM) theory remains a major challenge, as  many analytic tools such as integrability become less effective. Giant graviton operators \cite{McGreevy:2000cw,Grisaru:2000zn,Hashimoto:2000zp,Balasubramanian:2001nh,Corley:2001zk} provide an ideal probe of nonplanar physics. Their conformal dimensions scale linearly with the rank $N$ of the gauge group, so that genuine nonplanar effects survive even in the infinite $N$ limit. Recently, there has been significant progress in computing correlators of giant gravitons at strong coupling \cite{Bissi:2011dc,Caputa:2012yj,Lin:2012ey,Kristjansen:2015gpa,Yang:2021kot,Holguin:2022zii,Chen:2025yxg, Holguin:2025dei,Chen:2026ium, Chen:2026fnf,Chen:2026yzm} \footnote{See also \cite{Jiang:2023uut,Wu:2025ott,He:2026ios,Chen:2026zzk} for perturbative results, \cite{Jiang:2019xdz,Jiang:2019zig,He:2026onf,Georgoudis:2026flq} for structure constants from integrability and \cite{Brown:2024tru,Brown:2025huy,Brown:2026dhy,Ceplak:2026amv} for integrated four-point functions from supersymmetric localization.}. In particular, the bootstrap strategy, which was initiated in \cite{Rastelli:2016nze,Rastelli:2017udc}, was extended to four-point functions involving two light single-particle $\frac{1}{2}$-BPS operators and two identical heavy giant graviton operators in \cite{Chen:2025yxg,Chen:2026ium,Chen:2026yzm}. These correlators have been obtained for arbitrary dimensions of the light operators and for both sphere and dual giant gravitons of any allowed size. They also exhibit the hidden ten-dimensional conformal symmetry originally discovered for four light operators \cite{Caron-Huot:2018kta}. Moreover, it was shown in \cite{Chen:2026yzm} that all these correlators are related by $SO(2,10)$ rotations and the hidden conformal symmetry in ten dimensions.

\begin{figure}[h]
    \centering
\includegraphics[width=0.5\textwidth]{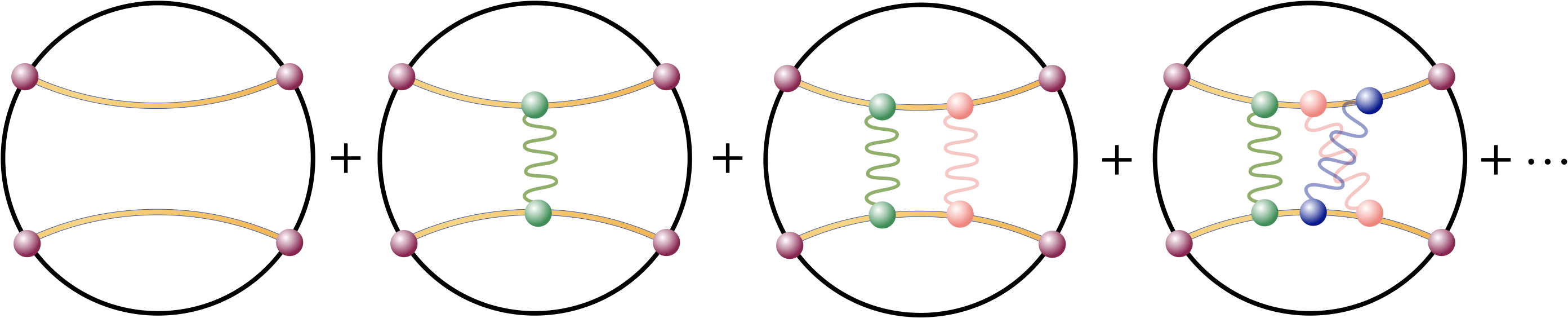}
    \caption{Exponentiation of exchange Witten diagrams in a channel. The two geodesics represent the giant gravitons, and each wavy line denotes an independent sum over the allowed KK modes. The full correlator is the sum over the three channels related by crossing. }
    \label{fig:diagram_exponentiation}
\end{figure}

Four-point functions of four heavy operators pose a genuinely new challenge \footnote{Very recently, three-point functions of three giant gravitons were also computed holographically in \cite{Anempodistov:2026axv}}. This is true even for the simplest case of four maximal giant gravitons, which has only been computed to low orders at weak coupling \cite{Vescovi:2021fjf,CoronadoKomatsu2026}. In this Letter, we compute it at infinite 't Hooft coupling. Unlike in the previous cases, infinitely many Witten diagrams contribute to the giant graviton four-point function already at leading order in large $N$, and they are all of the exchange type (Fig. \ref{fig:diagram_exponentiation}). The infinity arises from two sources. First,  the couplings of light supergravity modes to giant gravitons are of order one in the large-$N$ expansion. Consequently, diagrams with arbitrarily many exchanges contribute and exponentiate in the correlator. Second, the exchanged supergravity modes can have arbitrarily high Kaluza-Klein (KK) levels. The four-point function is therefore a sum over three channels, each given by the exponential of an infinite sum of exchange Witten diagrams.

The problem also comes with its own simplifications. The individual exchange diagrams are geodesic Witten diagrams and are therefore proportional to conformal blocks, which are kinematic objects \cite{Hijano:2015zsa}. Superconformal symmetry further organizes them into superconformal blocks of $\frac{1}{2}$-BPS multiplets. The only dynamical input is the protected three-point function of two maximal giant gravitons and the light superconformal primary of each multiplet. The calculation thus boils down to an infinite resummation of four-dimensional CFT data.

In this Letter, we perform the sum exactly and obtain the giant graviton four-point function in closed form as elliptic integrals. Remarkably, ten-dimensional conformal geometry emerges from this resummation of CFT data in a natural way. Upon Weyl transforming AdS$_5\times$S$^5$ into flat $\mathbb{R}^{10}$, the worldvolumes of two giant graviton D3-branes become two four-spheres. We find that their positions and orientations are directly related to the defining polynomial of the elliptic curve. This observation allows us to rewrite the elliptic integral as a double integral over the two four-spheres with a simple rational kernel. At short distances, we recover precisely the interaction between D3-branes at angles in flat space.

\section{Exponentiated diagrams}
We consider the four-point function
\begin{equation}
G(x_i,t_i)=\langle \mathcal{D}(x_1,t_1)\mathcal{D}(x_2,t_2) \mathcal{D}(x_3,t_3) \mathcal{D}(x_4,t_4) \rangle\;,
\end{equation}
of the maximal giant graviton operator  
\begin{equation}
\mathcal{D}(x,t)={\rm det}\left(X(x)\cdot t\right)\;,
\end{equation}
where $X^I(x)$ with $I=1,2,\ldots,6$ are the six scalar fields of $\mathcal{N}=4$ SYM and $t^I$ are null R-symmetry polarization vectors satisfying $t\cdot t=0$. At leading order in $1/N$ and infinite 't Hooft coupling, the exchange Witten diagrams exponentiate as illustrated in Fig. \ref{fig:diagram_exponentiation}. To see this, we note that the normalized three-point coupling is of order one
\begin{equation}
\frac{\langle \mathcal{D}\mathcal{D}\Psi_k\rangle}{\langle \mathcal{D}\mathcal{D}\rangle}\propto a_{\Psi_k}\sim \mathcal{O}(1)\;.
\end{equation}
Here the exchanged fields $\Psi_k$, as are listed in Table \ref{tab:modes}, belong to short superconformal multiplets labelled by the KK level $k=2,3,\ldots$. Each single exchange Witten diagram $W_{\Psi_k}$ is therefore also of order one. We can thus exchange arbitrarily many supergravity modes at leading order in $1/N$. The exchanges are independent at this order and summing over them gives an exponential for each of the three possible pairings \footnote{Since the bulk and D3-brane actions scale as $N^2$ and $N$, respectively, genuine multi-particle emission from a single vertex is suppressed at large $N$. The exchanges are therefore independent and exponentiate.}. We have
\begin{equation}
G=G_{12|34}+G_{13|24}+G_{14|23}\;,
\end{equation}
where in each channel
\begin{equation*}
G_{12|34}=K \exp\left(K^{-1}\sum_{\Psi_k} a^2_{\Psi_k}Y_{\Psi_k}^{12|34}(t_i)W_{\Psi_k}^{12|34}(x_i)\right)\;.
\end{equation*}
Here $K=(t_{12}t_{34})^N(x_{12}^2x_{34}^2)^{-N}$ is a kinematic factor with $t_{ij}=t_i\cdot t_j$ and $x_{ij}=x_i-x_j$.
Note that the exponent depends only on the cross ratios
\begin{equation}
\begin{split}
  {}&  U=\frac{x_{12}^2x_{34}^2}{x_{13}^2x_{24}^2}=z\bar{z}\;,\quad V=\frac{x_{14}^2x_{23}^2}{x_{13}^2x_{24}^2}=(1-z)(1-\bar{z})\;,\\
  {}& \sigma=\frac{t_{13}t_{24}}{t_{12}t_{34}}=\alpha\bar{\alpha}\;,\quad \tau=\frac{t_{14}t_{23}}{t_{12}t_{34}}=(1-\alpha)(1-\bar{\alpha})\;.
\end{split}
\end{equation}
Each exchange Witten diagram is accompanied by an R-symmetry polynomial $Y_{\Psi_k}(t_i)$ capturing the information of the associated R-symmetry representation. There are two further simplifications. First, the integrals in the exchange Witten diagrams are localized to a pair of geodesics traced out by the two giant gravitons in AdS$_5$. These are precisely the geodesic Witten diagrams which evaluate to conformal blocks \cite{Hijano:2015zsa}. Second, only even KK levels $k=2m$ are allowed by the selection rules. For fixed $m$, superconformal symmetry organizes the various contributions into a single superconformal block \cite{Nirschl:2004pa,Dolan:2004mu}
\begin{equation}
a_{s_{2m}}^2\mathcal{B}_{2m}=K^{-1}\sum_{\Psi_{2m}} a^2_{\Psi_{2m}}Y_{\Psi_{2m}}^{12|34}(t_i)W_{\Psi_{2m}}^{12|34}(x_i)\,,
\end{equation}
where the only dynamical input is the squared OPE coefficient $a_{s_{2m}}^2=2/m$ of the superconformal primary $s_{2m}$ \cite{Yang:2021kot,Chen:2026ium}. Therefore, the giant graviton correlator becomes
\begin{equation}\label{G1234}
G_{12|34}=K \exp\left(\sum_{m=1}^\infty \frac{2}{m}\mathcal{B}_{2m}(z,\bar{z};\alpha,\bar{\alpha})\right)\;,
\end{equation}
and similarly for the other two channels. Before performing the sum, let us recall that the superconformal Ward identities allow us to write $G$ as \cite{Eden:2000bk,Nirschl:2004pa}
\begin{equation}\label{solscfWardid}
G=G_0+t_{12}^2t_{34}^2x_{13}^4x_{24}^4R H\;,
\end{equation}
with $R=(1-z\alpha)(1-z\bar{\alpha})(1-\bar{z}\alpha)(1-\bar{z}\bar{\alpha})$. Here $G_0$ is the free theory correlator and $H$ is a crossing symmetric reduced correlator. The former has been computed in \cite{Vescovi:2021fjf} and reads 
\begin{equation}\label{G0}
G_0=K\,\frac{V}{(1-U\sigma)(V-U\tau)}+\text{crossing terms}\;.
\end{equation}

\begin{table}[t]
\begin{tabular}{c|cccccc}
\hline\hline
$\Psi_k$ & $s_k$ & $A_k$ & $\varphi_k$ & $C_k$ & $t_k$ & $r_k$ \\
\hline
$\Delta$ & $k$ & $k+1$ & $k+2$ & $k+3$ & $k+4$ & $k+2$ \\
$\ell$   & $0$ & $1$ & $2$ & $1$ & $0$ & $0$ \\
$q$    & $k$ & $k-2$ & $k-2$ & $k-4$ & $k-4$ & $k-4$ \\
$p$    & $0$ & $1$ & $0$ & $1$ & $0$ & $2$ \\
\hline\hline
\end{tabular}
\caption{Exchanged supergravity KK modes, labeled by dimension $\Delta$, spin $\ell$ and $SU(4)$ representation $[p,q,p]$. Modes with negative Dynkin labels are absent.}
\label{tab:modes}
\setlength{\tabcolsep}{4pt}
\end{table}

\section{Exact resummation}
Let us introduce
\begin{equation}\label{defababarbar}
a=\frac{2}{z}-1\;,\quad \bar{a}=\frac{2}{\bar{z}}-1\;,\quad b=2\alpha-1\;,\quad \bar{b}=2\bar{\alpha}-1\;,
\end{equation}
and define
\begin{equation}\label{defr}
r=\frac{(\bar{b}-a)(b-\bar{a})}{(\bar{a}-a)(\bar{b}-b)}\;.
\end{equation}
The short superconformal blocks \cite{Nirschl:2004pa,Dolan:2004mu} can be written as
\begin{equation}\label{calB2m}
\mathcal{B}_{2m}=(r+1)h_m(a,\bar{b})h_m(\bar{a},b)-rh_m(a,b)h_m(\bar{a},\bar{b})\;,
\end{equation}
where
\begin{equation}\label{hmab}
h_m(a,b)=m(Q_{m-1}(a)P_m(b)-Q_m(a)P_{m-1}(b))\;,
\end{equation}
with $P_m$, $Q_m$ being the Legendre functions of the first and second kinds. To perform the sum in (\ref{G1234}), it is convenient to bring all four Legendre functions to the same degree. For this purpose, we introduce the differential operator
\begin{equation}\label{diffopD}
\mathscr D=(r+1)(L_a-L_{\bar b})(L_{\bar a}-L_b)-r(L_a-L_b)(L_{\bar a}-L_{\bar b})\,,
\end{equation}
where $L_u=(u^2-1)\partial_u$. Using the recurrence relations of Legendre functions, we get
\begin{equation*}
\frac{\mathcal{B}_{2m}}m+\frac{\mathcal{B}_{2m+2}}{m+1}
=\frac{2m+1}{m(m+1)}\mathscr{D}\! \big[Q_m(a)Q_m(\bar a) P_m(b)P_m(\bar b)\big].
\end{equation*}
Denoting the exponent of (\ref{G1234}) as $\Theta$, we can rewrite it as
\begin{eqnarray}
 \Theta&=&\sum_{m=1}^\infty \frac{2}{m}\mathcal{B}_{2m}(z,\bar{z};\alpha,\bar{\alpha}) \label{defTheta}\\
\nonumber &=&\mathcal{B}_2+\mathscr{D}\sum_{m\geq 1}\frac{2m+1}{m(m+1)}
Q_m(a)Q_m(\bar a)P_m(b)P_m(\bar b)\;.
\end{eqnarray}
To proceed, we use the identity
\begin{equation}\label{eq:heine}
\sum_{m=0}^\infty(2m+1)Q_m(a)P_m(b)P_m(t)
=\frac1{\sqrt{\Delta_{ab}(t)}}\;,
\end{equation}
where $\Delta_{ab}(t)=t^2-2abt+a^2+b^2-1$ \footnote{This
identity follows from Heine's formula upon averaging over
the azimuthal angle and using the addition theorem for
Legendre polynomials \cite{DLMFformula}.}. Recalling
\begin{equation}\label{Legendreid}
\begin{split}
{}&\int_{-1}^t P_m(s)\,ds=-\frac{1-t^2}{m(m+1)}P_m'(t)\;,\\
{}&\int_{-1}^1(1-t^2)P_m'(t)P_n'(t)\,dt =\frac{2m(m+1)}{2m+1}\delta_{mn}\;,
\end{split}
\end{equation}
we can use two copies of (\ref{eq:heine}) to perform the sum. This gives us the exact resummed exponent
\begin{equation}\label{exactTheta}
\Theta=\mathcal{B}_2+\frac{1}{2}\mathscr D
\int_{-1}^1 \frac{\Phi_{ab}(t)\Phi_{\bar a\bar b}(t)} {1-t^2}\,dt\;,
\end{equation}
where
\begin{equation}\label{defPhiab}
\Phi_{ab}(t)=\int_{-1}^t ds \left(\frac{1}{\sqrt{\Delta_{ab}(s)}}-Q_0(a)\right)\;,
\end{equation}
with $Q_0(a)=\frac{1}{2}\log\frac{a+1}{a-1}$.
The remaining integrals can be performed in terms of elliptic integrals. But the expression is quite lengthy so we only present it in the Supplemental Material, see (\ref{S:elliptic}). 

\section{Free and Reduced correlators}

Let us now see how the free correlator and the $R$ factor in (\ref{solscfWardid}) emerge from resummation. The first step is to act with the differential operator (\ref{diffopD}). This simplifies the integrand considerably since the derivatives of $\Phi_{ab}$ are algebraic
\begin{equation}\label{derivativePhiab}
\begin{aligned}
(a^2-1)\partial_a\Phi_{ab}(t)
&=t+\frac{b-at}{\sqrt{\Delta_{ab}(t)}}\;,\\
\partial_a\partial_b\Phi_{ab}(t)
&=\frac{1-t^2}{\Delta_{ab}(t)^{3/2}}\;.
\end{aligned}
\end{equation}
Using these relations and integrating by parts, we can express $\Theta$ as a combination of elementary logarithms and an elliptic integral associated with the curve
\begin{equation}\label{ycurve}
y^2=\Delta_{ab}(t)\Delta_{\bar a\bar b}(t)\;.
\end{equation}
Notice that the variables in this curve are naturally paired as $(a,b)$ and $(\bar a,\bar b)$. To make contact with the geometry, however, it is useful to group them instead as $(a,\bar a)$ and $(b,\bar b)$. For this purpose, we introduce
\begin{equation}\label{xiEtaDef}
\xi_\pm=\frac{1\pm\sqrt V}{\sqrt U}\;,\qquad
\eta_\pm=\sqrt{\tau}\pm\sqrt{\sigma}\;.
\end{equation}
Here $\xi_+=\cosh d_{\rm geo}$ with $d_{\rm geo}$ being the minimum separation between the two AdS geodesics, while $\xi_-=-\cos\varphi$ characterizes their relative orientation. Similarly, $\eta_\pm$ are the cosines of the two relative angles between the wrapped three-spheres. In terms of these variables, the elliptic curve can be rewritten as
\begin{equation}\label{Qcurve}
Y^2=Q(x)=\prod_{\epsilon=\pm}\big[(1-\xi_\epsilon^2 x)(1-\eta_\epsilon^2 x)\big]\;.
\end{equation}
The equivalence can be established by 
\begin{equation}\label{dtydx2Y}
t=\frac{Y-\omega x^2-\chi x/2}{x-1}\;,
\qquad
\frac{dt}{y}=\frac{dx}{2Y}\;,
\end{equation}
where $\omega=\xi_+\xi_-\eta_+\eta_-$ and $\chi=a\bar b+\bar a b$. The two branches $Y=\pm\sqrt{Q(x)}$ together cover the original integration interval $t\in[-1,1]$, with $x$ ranging from $0$ to $\xi_+^{-2}$.

To obtain the transformed integrand, we write $Q(x)$ as
\begin{equation}\label{Qexpand}
Q(x)=1-Tx+e_2x^2-e_3x^3+\omega^2x^4\;,
\end{equation}
where $T=\xi_+^2+\xi_-^2+\eta_+^2+\eta_-^2$, and $e_2$, $e_3$ are the elementary symmetric polynomials in the four squared variables. We further define
\begin{equation}\label{d0d1pLambda}
\begin{aligned}
d_0&=T^2-4e_2-8\omega\;,\quad
d_1=d_0+4(e_3+T\omega)\;,\\
p(x)&=1-\frac{T}{2}x-\omega x^2\;,\quad
\Lambda(x)=d_0(1-x)+d_1x\;.
\end{aligned}
\end{equation}
The reason for introducing $p(x)$ is that its square differs from $Q(x)$ only by a small remainder. More precisely, we have
\begin{equation}\label{pQLambda}
p(x)^2-Q(x)=\frac{x^2}{4}\Lambda(x)\;.
\end{equation}
With the help of (\ref{pQLambda}), we find that the transformed integrand is simply
\begin{equation}
-\frac{d_1p(x)}{(1-x)\Lambda(x)\sqrt{Q(x)}}\;,
\end{equation}
up to a total derivative. Combining the boundary term with the logarithms obtained earlier, we arrive at \footnote{Here the result is initially derived in a region where the integration contour is free of singularities and is understood elsewhere by analytic continuation of the two terms together.}
\begin{equation}\label{Thetalogint}
\Theta=\log\frac{(\xi_+^2-\xi_-^2)^2}{d_0}-d_1\int_0^{\xi_+^{-2}}\frac{p(x)\,dx}{(1-x)\Lambda(x)\sqrt{Q(x)}}\;.
\end{equation}
The details of the calculation are given in Sec. S2 of the Supplemental Material.
Using the definitions of the cross ratios, we find
\begin{equation*}
\frac{(\xi_+^2-\xi_-^2)^2}{d_0}=\frac{V}{(1-U\sigma)(V-U\tau)} \equiv f_0\;, \;\; d_1=\frac{16R}{U^2}\;.
\end{equation*}
We recognize that $Kf_0$ is precisely the contribution of the $12|34$ channel to the free correlator $G_0$ in (\ref{G0}). Moreover, the second identity shows that the remaining part of the exponent is proportional to the universal $R$ factor in (\ref{solscfWardid}). Recalling $G_{12|34}=Ke^{\Theta}$, we therefore obtain
\begin{equation}\label{G1234f0I}
\begin{aligned}
G_{12|34}&=Kf_0\,e^{-d_1\mathcal I}\\
&=Kf_0+ \frac{16R}{U^2}\,Kf_0 \frac{e^{-d_1\mathcal I}-1}{d_1}\;,
\end{aligned}
\end{equation}
where
\begin{equation}\label{integralcalI}
\mathcal I=\int_0^{\xi_+^{-2}}\frac{p(x)\,dx}{(1-x)\Lambda(x)\sqrt{Q(x)}}\;.
\end{equation}
We see that the free correlator (\ref{G0}) comes out of the resummation together with the correct $R$ factor. This is a nontrivial check of our calculation. More importantly, the quartic $Q(x)$ is naturally associated with the relative geometry of the two giant graviton worldvolumes. This provides the starting point for rewriting the interacting contribution as an integral over the two branes.

\section{Hidden ten-dimensional structure}
Notice that in \eqref{integralcalI} the relative angle
between the two AdS geodesics enters on the same footing
as the two relative angles between the wrapped three-spheres.
As we will see, both the quartic $Q(x)$ and the extra
factor of $1-x$ have a simple geometric origin. In conformally flat coordinates on AdS$_5\times$S$^5$, a maximal giant graviton consists of an AdS geodesic and a wrapped internal S$^3$, which together form a conformal four-sphere $\Sigma\simeq {\rm S}^4$. In the twelve-dimensional conformal embedding space, each such sphere is the projective null cone of a six-dimensional Lorentzian plane. Let $W_1$, $W_2$ be the two planes associated with the pairs $(12)$ and $(34)$, and $\Pi_1$, $\Pi_2$ be the orthogonal projectors onto these planes. We choose pseudo-orthonormal frames $\mathcal{E}_i$ with $\mathcal{E}_i^TJ \mathcal{E}_i=\eta_{1,5}$, where $\eta_{1,5}={\rm diag}(-1,1,1,1,1,1)$ and $J$ is the ambient metric. We consider the composition $\Pi_1\Pi_2$ restricted to $W_1$. In the $\mathcal{E}_1$ basis, it is represented by the matrix
\begin{equation}\label{CGdef}
C=\eta_{1,5} M\eta_{1,5} M^T\;,\qquad M=\mathcal{E}_1^T J \mathcal{E}_2\;.
\end{equation}
In a suitable frame (see details in Supplemental Material), $M=\operatorname{diag}(-\xi_+,\xi_-,\eta_+,\eta_-,1,1)$. Remarkably, the characteristic polynomial of $C$ reproduces exactly the quartic appearing in the CFT result
\begin{equation}\label{detCQ}
\det(1-xC)=(1-x)^2Q(x)\;.
\end{equation}
This gives a geometric meaning to $Q(x)$ and the determinant allows us to convert (\ref{integralcalI}) into a brane worldvolume integral. The key ingredient is the identity
\begin{equation}\label{Gaussianid}
\int_{{\rm S}^4}d\mu(v)\,(v^T\mathbf B v)^{-5/2}=\frac{1}{\sqrt{\det\mathbf B}}\;,
\end{equation}
where \(\mathbf B\) is a positive-definite \(5\times5\) matrix and \(d\mu\) is the normalized S$^4$ measure. Taking \(S=\operatorname{diag}(\xi_-,\eta_+,\eta_-,1,1)\), we obtain
\begin{equation*}
\frac{1}{(1-x)\sqrt{Q(x)}}=\frac{1}{\sqrt{1-\xi_+^2x}}
\int_{{\rm S}^4}\frac{d\mu(v)}{(1-x|Sv|^2)^{5/2}}\;.
\end{equation*}
Substituting this identity into (\ref{integralcalI}) gives
\begin{equation}\label{Fq1dint}
\begin{aligned}
\Theta-\log f_0&=-d_1\int_{{\rm S}^4}d\mu(v)\,F(q)\;,\\
F(q)&=\int_0^{\xi_+^{-2}}\frac{p(x)\,dx}{\Lambda(x)\sqrt{1-\xi_+^2x}(1-qx)^{5/2}}\;,
\end{aligned}
\end{equation}
where $q=|Sv|^2$. We have thus converted the elliptic integral into an average over one of the two S$^4$.

The remaining one-dimensional integral $F(q)$ can also be interpreted as an average over the other S$^4$. To see this, we parameterize the two spheres by unit vectors $u,v\in {\rm S}^4$, and introduce
\begin{equation*}
\delta=\xi_+-u^TSv,\quad
s_1=\xi_+^2-|S^Tu|^2,\quad
s_2=\xi_+^2-|Sv|^2.
\end{equation*}
They have intrinsic meanings in embedding space
\begin{equation*}
\delta=-P_1\cdot P_2,\;\;
s_1=\big[(1-\Pi_2)P_1\big]^2,\;\; s_2=\big[(1-\Pi_1)P_2\big]^2\;,
\end{equation*}
where $P_i\in\Sigma_i$ are null vectors representing points on $\Sigma_i$. Thus $\delta$ describes the point-to-point separation, while $s_i$ measures the squared distance of a point from the plane of the other sphere. 

For fixed $v$, let $\zeta$ be the cosine of the angle between $u$ and $Sv$. We have $\delta=\xi_+-\sqrt q\,\zeta$ and $s_2=\xi_+^2-q$. Integrating a function of $\delta$ and $s_2$ over $u$ thus amounts to integrating over $\zeta$ with measure $\frac34(1-\zeta^2)d\zeta$. Conversely, we can bring $F(q)$ into this form by a change of variables followed by a conformal transformation on S$^4$, whose Jacobian gives rise to the factor $1/\delta^4$. We leave the details to the Supplemental Material
and give the result here
\begin{equation}\label{FqS3int}
F(q)=\frac{2}{3d_0}
\int_{{\rm S}^4}d\mu(u)\,
\frac{\mathcal K(\delta,s_2)}{\delta^4}\;.
\end{equation}
The function $\mathcal K$ is given by
\begin{equation}\label{Phi10def}
\mathcal K(\delta,s)
=s+2\frac{Ag+B(s-\xi_+\delta)^2}{(\xi_+^2-1+\kappa)g+(s-\xi_+\delta)^2}\;,
\end{equation}
where $\kappa=d_1/d_0$ and
\begin{equation}\label{defgellABGamma}
\begin{gathered}
g=2\xi_+\delta-\delta^2-s\;,\\
A=\xi_+^4-\frac T2 \xi_+^2-\omega,\quad B=\xi_+^2+1-\frac T2-\kappa.
\end{gathered}
\end{equation}
Interchanging the two spheres gives an equivalent representation involving $s_1$. Averaging the two expressions, we obtain our final result
\begin{equation}\label{doubleS4int10d}
\Xi=\frac13
\int_{\Sigma_1}d\mu_1
\int_{\Sigma_2}d\mu_2\,
\frac{\mathcal K(\delta,s_1)+\mathcal K(\delta,s_2)}
{\delta^4}\;.
\end{equation}
Here $\Theta-\log f_0=-\kappa\Xi$. Consequently, the \((12)(34)\)-channel contribution becomes
\begin{equation}\label{eq:braneChannel}
G_{12|34}=Kf_0\,e^{-\kappa\Xi}\;,\qquad \kappa=\frac{Rf_0}{V}\;.
\end{equation}

\section{Various limits}
Our result has simple limiting behaviors with clear physical interpretations. At large separation, $\xi_+\to\infty$, the interaction exponent behaves as
\begin{equation}
-\kappa\Xi\sim-\frac{4}{3\xi_+^2}
\sim-\frac{16}{3}e^{-2d_{\rm geo}}\;,
\end{equation}
where the decay is controlled by the lightest exchanged supergravity multiplet, in agreement with the OPE.

At short separation, $\xi_+\to1^+$, with fixed generic relative orientations, we instead find
\begin{equation}
-\kappa\Xi\sim
-\frac{\pi}{2\sqrt{\xi_+^2-1}}\,
\frac{1-\xi_-^2-\eta_+^2-\eta_-^2-2\xi_-\eta_+\eta_-}
{\sqrt{(1-\xi_-^2)(1-\eta_+^2)(1-\eta_-^2)}}\;.
\end{equation}
Since $\sqrt{\xi_+^2-1}\sim d_{\rm geo}$, this instead gives
a power-law interaction. This singularity has a natural interpretation in ten-dimensional flat space \footnote{Here we take a natural flat-space limit with $\xi_+\to 1^+$ and fixed $\varphi$, without a systematic derivation analogous to \cite{Okuda:2010ym,Penedones:2010ue,Chen:2025cod}.}. At distances much smaller than the AdS radius $L$, the giant graviton worldvolumes locally approach flat D3-branes with three relative angles whose cosines are $-\xi_-,\eta_+,\eta_-$. At vanishing separation, the two worldvolumes intersect along a common circle of length $2\pi L$. Taking $L\to\infty$ while keeping the proper separation $\ell_{\rm phys}=Ld_{\rm geo}$ fixed, the interaction per unit length approaches
\begin{equation}\label{eq:flatInteraction}
\frac{-\kappa\Xi}{2\pi L}\sim-\frac{1}{4\ell_{\rm phys}}\,
\frac{1-\xi_-^2-\eta_+^2-\eta_-^2-2\xi_-\eta_+\eta_-}
{\sqrt{(1-\xi_-^2)(1-\eta_+^2)(1-\eta_-^2)}}\;.
\end{equation}
Remarkably, both the inverse-distance behavior and the angular dependence agree exactly with the flat-space interaction between D3-branes at angles obtained from exchanging massless closed-string modes \cite{Green:1996um,SheikhJabbari:1997cv,Gomez-Reino:2002yja}. It is interesting to note that the square of the angular numerator in (\ref{eq:flatInteraction}) is just the flat-space limit of $16R/U^2$, as follows from (\ref{pQLambda}). Thus the zeros of the superconformal prefactor $R$ correspond in this limit to the supersymmetric orientations of the two D3-branes for which the force vanishes.

\section{Discussion and outlook}
In this Letter, we computed the correlation function of four maximal giant graviton operators at infinite coupling by exactly resumming an infinite tower of CFT data. Perhaps the most remarkable feature of our results is the emergence of ten-dimensional conformal geometry. In fact, we have also reproduced the elliptic integral result by a direct ten-dimensional calculation, treating the two D3-branes as sources in type IIB supergravity on AdS$_5\times$S$^5$ and integrating out the supergravity fields \footnote{The details of this more technical derivation will be presented in a separate publication.}. This provides a complementary perspective on the geometric structure uncovered by the resummation.

Our results open up several interesting directions. It would be interesting to extend the calculation to non-maximal and dual giant gravitons, and investigate whether the unification via $SO(2,10)$ rotations observed in \cite{Chen:2026yzm} persists. Another important direction is to go beyond the supergravity limit. In the flat-space limit, the exponentiated supergravity exchanges have a natural stringy completion in terms of the cylinder amplitude in the closed-string channel. It would be particularly interesting to understand open-closed string duality directly at the level of CFT data. Furthermore, by extending the approach of \cite{Alday:2026frs}, one could study the first curvature correction to the cylinder amplitude in AdS.

\vspace{0.3cm}
\noindent{\bf Acknowledgments.} The work of Q.C., Z.H. and X.Z. is supported by NSFC Grant No. 12275273 and funds from the Chinese Academy of Sciences. Z.H. is also supported by the NSFC Grant No. 12547189. The work of Y.J. is supported by the NSFC through Grant No. 12575073.

\vspace{0.1cm}
\noindent{\bf AI Use Disclosure.} The ideas and main strategies are due to the authors. ChatGPT provided nontrivial insights in several analytic manipulations. We also used ChatGPT to perform checks and polish the draft. The authors take full responsibility for all the results presented in this paper.

\bibliography{refs}

\begin{thebibliography}{53}%
\makeatletter
\providecommand \@ifxundefined [1]{%
 \@ifx{#1\undefined}
}%
\providecommand \@ifnum [1]{%
 \ifnum #1\expandafter \@firstoftwo
 \else \expandafter \@secondoftwo
 \fi
}%
\providecommand \@ifx [1]{%
 \ifx #1\expandafter \@firstoftwo
 \else \expandafter \@secondoftwo
 \fi
}%
\providecommand \natexlab [1]{#1}%
\providecommand \enquote  [1]{``#1''}%
\providecommand \bibnamefont  [1]{#1}%
\providecommand \bibfnamefont [1]{#1}%
\providecommand \citenamefont [1]{#1}%
\providecommand \href@noop [0]{\@secondoftwo}%
\providecommand \href [0]{\begingroup \@sanitize@url \@href}%
\providecommand \@href[1]{\@@startlink{#1}\@@href}%
\providecommand \@@href[1]{\endgroup#1\@@endlink}%
\providecommand \@sanitize@url [0]{\catcode `\\12\catcode `\$12\catcode
  `\&12\catcode `\#12\catcode `\^12\catcode `\_12\catcode `\%12\relax}%
\providecommand \@@startlink[1]{}%
\providecommand \@@endlink[0]{}%
\providecommand \url  [0]{\begingroup\@sanitize@url \@url }%
\providecommand \@url [1]{\endgroup\@href {#1}{\urlprefix }}%
\providecommand \urlprefix  [0]{URL }%
\providecommand \Eprint [0]{\href }%
\providecommand \doibase [0]{https://doi.org/}%
\providecommand \selectlanguage [0]{\@gobble}%
\providecommand \bibinfo  [0]{\@secondoftwo}%
\providecommand \bibfield  [0]{\@secondoftwo}%
\providecommand \translation [1]{[#1]}%
\providecommand \BibitemOpen [0]{}%
\providecommand \bibitemStop [0]{}%
\providecommand \bibitemNoStop [0]{.\EOS\space}%
\providecommand \EOS [0]{\spacefactor3000\relax}%
\providecommand \BibitemShut  [1]{\csname bibitem#1\endcsname}%
\let\auto@bib@innerbib\@empty
%</preamble>
\bibitem [{\citenamefont {McGreevy}\ \emph {et~al.}(2000)\citenamefont
  {McGreevy}, \citenamefont {Susskind},\ and\ \citenamefont
  {Toumbas}}]{McGreevy:2000cw}%
  \BibitemOpen
  \bibfield  {author} {\bibinfo {author} {\bibfnamefont {J.}~\bibnamefont
  {McGreevy}}, \bibinfo {author} {\bibfnamefont {L.}~\bibnamefont {Susskind}},\
  and\ \bibinfo {author} {\bibfnamefont {N.}~\bibnamefont {Toumbas}},\
  }\bibfield  {title} {\bibinfo {title} {{Invasion of the giant gravitons from
  Anti-de Sitter space}},\ }\href
  {https://doi.org/10.1088/1126-6708/2000/06/008} {\bibfield  {journal}
  {\bibinfo  {journal} {JHEP}\ }\textbf {\bibinfo {volume} {06}},\ \bibinfo
  {pages} {008}},\ \Eprint {https://arxiv.org/abs/hep-th/0003075}
  {arXiv:hep-th/0003075} \BibitemShut {NoStop}%
\bibitem [{\citenamefont {Grisaru}\ \emph {et~al.}(2000)\citenamefont
  {Grisaru}, \citenamefont {Myers},\ and\ \citenamefont
  {Tafjord}}]{Grisaru:2000zn}%
  \BibitemOpen
  \bibfield  {author} {\bibinfo {author} {\bibfnamefont {M.~T.}\ \bibnamefont
  {Grisaru}}, \bibinfo {author} {\bibfnamefont {R.~C.}\ \bibnamefont {Myers}},\
  and\ \bibinfo {author} {\bibfnamefont {O.}~\bibnamefont {Tafjord}},\
  }\bibfield  {title} {\bibinfo {title} {{SUSY and goliath}},\ }\href
  {https://doi.org/10.1088/1126-6708/2000/08/040} {\bibfield  {journal}
  {\bibinfo  {journal} {JHEP}\ }\textbf {\bibinfo {volume} {08}},\ \bibinfo
  {pages} {040}},\ \Eprint {https://arxiv.org/abs/hep-th/0008015}
  {arXiv:hep-th/0008015} \BibitemShut {NoStop}%
\bibitem [{\citenamefont {Hashimoto}\ \emph {et~al.}(2000)\citenamefont
  {Hashimoto}, \citenamefont {Hirano},\ and\ \citenamefont
  {Itzhaki}}]{Hashimoto:2000zp}%
  \BibitemOpen
  \bibfield  {author} {\bibinfo {author} {\bibfnamefont {A.}~\bibnamefont
  {Hashimoto}}, \bibinfo {author} {\bibfnamefont {S.}~\bibnamefont {Hirano}},\
  and\ \bibinfo {author} {\bibfnamefont {N.}~\bibnamefont {Itzhaki}},\
  }\bibfield  {title} {\bibinfo {title} {{Large branes in AdS and their field
  theory dual}},\ }\href {https://doi.org/10.1088/1126-6708/2000/08/051}
  {\bibfield  {journal} {\bibinfo  {journal} {JHEP}\ }\textbf {\bibinfo
  {volume} {08}},\ \bibinfo {pages} {051}},\ \Eprint
  {https://arxiv.org/abs/hep-th/0008016} {arXiv:hep-th/0008016} \BibitemShut
  {NoStop}%
\bibitem [{\citenamefont {Balasubramanian}\ \emph {et~al.}(2002)\citenamefont
  {Balasubramanian}, \citenamefont {Berkooz}, \citenamefont {Naqvi},\ and\
  \citenamefont {Strassler}}]{Balasubramanian:2001nh}%
  \BibitemOpen
  \bibfield  {author} {\bibinfo {author} {\bibfnamefont {V.}~\bibnamefont
  {Balasubramanian}}, \bibinfo {author} {\bibfnamefont {M.}~\bibnamefont
  {Berkooz}}, \bibinfo {author} {\bibfnamefont {A.}~\bibnamefont {Naqvi}},\
  and\ \bibinfo {author} {\bibfnamefont {M.~J.}\ \bibnamefont {Strassler}},\
  }\bibfield  {title} {\bibinfo {title} {{Giant gravitons in conformal field
  theory}},\ }\href {https://doi.org/10.1088/1126-6708/2002/04/034} {\bibfield
  {journal} {\bibinfo  {journal} {JHEP}\ }\textbf {\bibinfo {volume} {04}},\
  \bibinfo {pages} {034}},\ \Eprint {https://arxiv.org/abs/hep-th/0107119}
  {arXiv:hep-th/0107119} \BibitemShut {NoStop}%
\bibitem [{\citenamefont {Corley}\ \emph {et~al.}(2002)\citenamefont {Corley},
  \citenamefont {Jevicki},\ and\ \citenamefont {Ramgoolam}}]{Corley:2001zk}%
  \BibitemOpen
  \bibfield  {author} {\bibinfo {author} {\bibfnamefont {S.}~\bibnamefont
  {Corley}}, \bibinfo {author} {\bibfnamefont {A.}~\bibnamefont {Jevicki}},\
  and\ \bibinfo {author} {\bibfnamefont {S.}~\bibnamefont {Ramgoolam}},\
  }\bibfield  {title} {\bibinfo {title} {{Exact correlators of giant gravitons
  from dual N=4 SYM theory}},\ }\href
  {https://doi.org/10.4310/ATMP.2001.v5.n4.a6} {\bibfield  {journal} {\bibinfo
  {journal} {Adv. Theor. Math. Phys.}\ }\textbf {\bibinfo {volume} {5}},\
  \bibinfo {pages} {809} (\bibinfo {year} {2002})},\ \Eprint
  {https://arxiv.org/abs/hep-th/0111222} {arXiv:hep-th/0111222} \BibitemShut
  {NoStop}%
\bibitem [{\citenamefont {Bissi}\ \emph {et~al.}(2011)\citenamefont {Bissi},
  \citenamefont {Kristjansen}, \citenamefont {Young},\ and\ \citenamefont
  {Zoubos}}]{Bissi:2011dc}%
  \BibitemOpen
  \bibfield  {author} {\bibinfo {author} {\bibfnamefont {A.}~\bibnamefont
  {Bissi}}, \bibinfo {author} {\bibfnamefont {C.}~\bibnamefont {Kristjansen}},
  \bibinfo {author} {\bibfnamefont {D.}~\bibnamefont {Young}},\ and\ \bibinfo
  {author} {\bibfnamefont {K.}~\bibnamefont {Zoubos}},\ }\bibfield  {title}
  {\bibinfo {title} {{Holographic three-point functions of giant gravitons}},\
  }\href {https://doi.org/10.1007/JHEP06(2011)085} {\bibfield  {journal}
  {\bibinfo  {journal} {JHEP}\ }\textbf {\bibinfo {volume} {2011}}\bibfield
  {number} {\bibinfo  {number} { (06)},\ \bibinfo {pages} {085}},\ }\Eprint
  {https://arxiv.org/abs/1103.4079} {arXiv:1103.4079 [hep-th]} \BibitemShut
  {NoStop}%
\bibitem [{\citenamefont {Caputa}\ \emph {et~al.}(2012)\citenamefont {Caputa},
  \citenamefont {de~Mello~Koch},\ and\ \citenamefont {Zoubos}}]{Caputa:2012yj}%
  \BibitemOpen
  \bibfield  {author} {\bibinfo {author} {\bibfnamefont {P.}~\bibnamefont
  {Caputa}}, \bibinfo {author} {\bibfnamefont {R.}~\bibnamefont
  {de~Mello~Koch}},\ and\ \bibinfo {author} {\bibfnamefont {K.}~\bibnamefont
  {Zoubos}},\ }\bibfield  {title} {\bibinfo {title} {{Extremal versus
  Non-Extremal Correlators with Giant Gravitons}},\ }\href
  {https://doi.org/10.1007/JHEP08(2012)143} {\bibfield  {journal} {\bibinfo
  {journal} {JHEP}\ }\textbf {\bibinfo {volume} {2012}}\bibfield  {number}
  {\bibinfo  {number} { (08)},\ \bibinfo {pages} {143}},\ }\Eprint
  {https://arxiv.org/abs/1204.4172} {arXiv:1204.4172 [hep-th]} \BibitemShut
  {NoStop}%
\bibitem [{\citenamefont {Lin}(2012)}]{Lin:2012ey}%
  \BibitemOpen
  \bibfield  {author} {\bibinfo {author} {\bibfnamefont {H.}~\bibnamefont
  {Lin}},\ }\bibfield  {title} {\bibinfo {title} {{Giant gravitons and
  correlators}},\ }\href {https://doi.org/10.1007/JHEP12(2012)011} {\bibfield
  {journal} {\bibinfo  {journal} {JHEP}\ }\textbf {\bibinfo {volume} {12}},\
  \bibinfo {pages} {011}},\ \Eprint {https://arxiv.org/abs/1209.6624}
  {arXiv:1209.6624 [hep-th]} \BibitemShut {NoStop}%
\bibitem [{\citenamefont {Kristjansen}\ \emph {et~al.}(2015)\citenamefont
  {Kristjansen}, \citenamefont {Mori},\ and\ \citenamefont
  {Young}}]{Kristjansen:2015gpa}%
  \BibitemOpen
  \bibfield  {author} {\bibinfo {author} {\bibfnamefont {C.}~\bibnamefont
  {Kristjansen}}, \bibinfo {author} {\bibfnamefont {S.}~\bibnamefont {Mori}},\
  and\ \bibinfo {author} {\bibfnamefont {D.}~\bibnamefont {Young}},\ }\bibfield
   {title} {\bibinfo {title} {{On the Regularization of Extremal Three-point
  Functions Involving Giant Gravitons}},\ }\href
  {https://doi.org/10.1016/j.physletb.2015.09.056} {\bibfield  {journal}
  {\bibinfo  {journal} {Phys. Lett. B}\ }\textbf {\bibinfo {volume} {750}},\
  \bibinfo {pages} {379} (\bibinfo {year} {2015})},\ \Eprint
  {https://arxiv.org/abs/1507.03965} {arXiv:1507.03965 [hep-th]} \BibitemShut
  {NoStop}%
\bibitem [{\citenamefont {Yang}\ \emph {et~al.}(2022)\citenamefont {Yang},
  \citenamefont {Jiang}, \citenamefont {Komatsu},\ and\ \citenamefont
  {Wu}}]{Yang:2021kot}%
  \BibitemOpen
  \bibfield  {author} {\bibinfo {author} {\bibfnamefont {P.}~\bibnamefont
  {Yang}}, \bibinfo {author} {\bibfnamefont {Y.}~\bibnamefont {Jiang}},
  \bibinfo {author} {\bibfnamefont {S.}~\bibnamefont {Komatsu}},\ and\ \bibinfo
  {author} {\bibfnamefont {J.-B.}\ \bibnamefont {Wu}},\ }\bibfield  {title}
  {\bibinfo {title} {{D-branes and orbit average}},\ }\href
  {https://doi.org/10.21468/SciPostPhys.12.2.055} {\bibfield  {journal}
  {\bibinfo  {journal} {SciPost Phys.}\ }\textbf {\bibinfo {volume} {12}},\
  \bibinfo {pages} {055} (\bibinfo {year} {2022})},\ \Eprint
  {https://arxiv.org/abs/2103.16580} {arXiv:2103.16580 [hep-th]} \BibitemShut
  {NoStop}%
\bibitem [{\citenamefont {Holguin}\ and\ \citenamefont
  {Weng}(2023)}]{Holguin:2022zii}%
  \BibitemOpen
  \bibfield  {author} {\bibinfo {author} {\bibfnamefont {A.}~\bibnamefont
  {Holguin}}\ and\ \bibinfo {author} {\bibfnamefont {W.~W.}\ \bibnamefont
  {Weng}},\ }\bibfield  {title} {\bibinfo {title} {{Orbit averaging coherent
  states: holographic three-point functions of AdS giant gravitons}},\ }\href
  {https://doi.org/10.1007/JHEP05(2023)167} {\bibfield  {journal} {\bibinfo
  {journal} {JHEP}\ }\textbf {\bibinfo {volume} {2023}}\bibfield  {number}
  {\bibinfo  {number} { (05)},\ \bibinfo {pages} {167}},\ }\Eprint
  {https://arxiv.org/abs/2211.03805} {arXiv:2211.03805 [hep-th]} \BibitemShut
  {NoStop}%
\bibitem [{\citenamefont {Chen}\ \emph
  {et~al.}(2025{\natexlab{a}})\citenamefont {Chen}, \citenamefont {Jiang},\
  and\ \citenamefont {Zhou}}]{Chen:2025yxg}%
  \BibitemOpen
  \bibfield  {author} {\bibinfo {author} {\bibfnamefont {J.}~\bibnamefont
  {Chen}}, \bibinfo {author} {\bibfnamefont {Y.}~\bibnamefont {Jiang}},\ and\
  \bibinfo {author} {\bibfnamefont {X.}~\bibnamefont {Zhou}},\ }\bibfield
  {title} {\bibinfo {title} {{Giant Graviton Correlators as Defect Systems}},\
  }\href {https://doi.org/10.1103/hg9p-hblr} {\bibfield  {journal} {\bibinfo
  {journal} {Phys. Rev. Lett.}\ }\textbf {\bibinfo {volume} {135}},\ \bibinfo
  {pages} {081602} (\bibinfo {year} {2025}{\natexlab{a}})},\ \Eprint
  {https://arxiv.org/abs/2503.22987} {arXiv:2503.22987 [hep-th]} \BibitemShut
  {NoStop}%
\bibitem [{\citenamefont {Holguin}(2025)}]{Holguin:2025dei}%
  \BibitemOpen
  \bibfield  {author} {\bibinfo {author} {\bibfnamefont {A.}~\bibnamefont
  {Holguin}},\ }\href@noop {} {\bibinfo {title} {{Semiclassics, branes, and
  extremality}}} (\bibinfo {year} {2025}),\ \Eprint
  {https://arxiv.org/abs/2512.24979} {arXiv:2512.24979 [hep-th]} \BibitemShut
  {NoStop}%
\bibitem [{\citenamefont {Chen}\ \emph
  {et~al.}(2026{\natexlab{a}})\citenamefont {Chen}, \citenamefont {Jiang},\
  and\ \citenamefont {Zhou}}]{Chen:2026ium}%
  \BibitemOpen
  \bibfield  {author} {\bibinfo {author} {\bibfnamefont {J.}~\bibnamefont
  {Chen}}, \bibinfo {author} {\bibfnamefont {Y.}~\bibnamefont {Jiang}},\ and\
  \bibinfo {author} {\bibfnamefont {X.}~\bibnamefont {Zhou}},\ }\bibfield
  {title} {\bibinfo {title} {{Defect approach to giant graviton dynamics}},\
  }\href {https://doi.org/10.1088/1361-6633/ae79a4} {\bibfield  {journal}
  {\bibinfo  {journal} {Rept. Prog. Phys.}\ }\textbf {\bibinfo {volume} {89}},\
  \bibinfo {pages} {067801} (\bibinfo {year} {2026}{\natexlab{a}})},\ \Eprint
  {https://arxiv.org/abs/2602.13570} {arXiv:2602.13570 [hep-th]} \BibitemShut
  {NoStop}%
\bibitem [{\citenamefont {Chen}\ \emph
  {et~al.}(2026{\natexlab{b}})\citenamefont {Chen}, \citenamefont {Du},
  \citenamefont {Paul},\ and\ \citenamefont {Zhou}}]{Chen:2026fnf}%
  \BibitemOpen
  \bibfield  {author} {\bibinfo {author} {\bibfnamefont {J.}~\bibnamefont
  {Chen}}, \bibinfo {author} {\bibfnamefont {X.-E.}\ \bibnamefont {Du}},
  \bibinfo {author} {\bibfnamefont {H.}~\bibnamefont {Paul}},\ and\ \bibinfo
  {author} {\bibfnamefont {X.}~\bibnamefont {Zhou}},\ }\bibfield  {title}
  {\bibinfo {title} {{Quantum gravity corrections to giant graviton
  correlators}},\ }\href {https://doi.org/10.1007/JHEP11(2026)208} {\bibfield
  {journal} {\bibinfo  {journal} {JHEP}\ }\textbf {\bibinfo {volume}
  {2026}}\bibfield  {number} {\bibinfo  {number} { (11)},\ \bibinfo {pages}
  {208}},\ }\Eprint {https://arxiv.org/abs/2607.25054} {arXiv:2607.25054
  [hep-th]} \BibitemShut {NoStop}%
\bibitem [{\citenamefont {Chen}\ \emph
  {et~al.}(2026{\natexlab{c}})\citenamefont {Chen}, \citenamefont {Huang},
  \citenamefont {Jiang},\ and\ \citenamefont {Zhou}}]{Chen:2026yzm}%
  \BibitemOpen
  \bibfield  {author} {\bibinfo {author} {\bibfnamefont {Q.}~\bibnamefont
  {Chen}}, \bibinfo {author} {\bibfnamefont {Z.}~\bibnamefont {Huang}},
  \bibinfo {author} {\bibfnamefont {Y.}~\bibnamefont {Jiang}},\ and\ \bibinfo
  {author} {\bibfnamefont {X.}~\bibnamefont {Zhou}},\ }\href@noop {} {\bibinfo
  {title} {{Giant Graviton Correlators: From Non-maximal to Dual, Bootstrap and
  Hidden Symmetry}}} (\bibinfo {year} {2026}{\natexlab{c}}),\ \Eprint
  {https://arxiv.org/abs/2611.13444} {arXiv:2611.13444 [hep-th]} \BibitemShut
  {NoStop}%
\bibitem [{Note1()}]{Note1}%
  \BibitemOpen
  \bibinfo {note} {See also \cite
  {Jiang:2023uut,Wu:2025ott,He:2026ios,Chen:2026zzk} for perturbative results,
  \cite {Jiang:2019xdz,Jiang:2019zig,He:2026onf,Georgoudis:2026flq} for
  structure constants from integrability and \cite
  {Brown:2024tru,Brown:2025huy,Brown:2026dhy,Ceplak:2026amv} for integrated
  four-point functions from supersymmetric localization.}\BibitemShut {Stop}%
\bibitem [{\citenamefont {Rastelli}\ and\ \citenamefont
  {Zhou}(2017)}]{Rastelli:2016nze}%
  \BibitemOpen
  \bibfield  {author} {\bibinfo {author} {\bibfnamefont {L.}~\bibnamefont
  {Rastelli}}\ and\ \bibinfo {author} {\bibfnamefont {X.}~\bibnamefont
  {Zhou}},\ }\bibfield  {title} {\bibinfo {title} {{Mellin amplitudes for
  $AdS_5\times S^5$}},\ }\href {https://doi.org/10.1103/PhysRevLett.118.091602}
  {\bibfield  {journal} {\bibinfo  {journal} {Phys. Rev. Lett.}\ }\textbf
  {\bibinfo {volume} {118}},\ \bibinfo {pages} {091602} (\bibinfo {year}
  {2017})},\ \Eprint {https://arxiv.org/abs/1608.06624} {arXiv:1608.06624
  [hep-th]} \BibitemShut {NoStop}%
%%CITATION = ARXIV:1608.06624;%%
\bibitem [{\citenamefont {Rastelli}\ and\ \citenamefont
  {Zhou}(2018)}]{Rastelli:2017udc}%
  \BibitemOpen
  \bibfield  {author} {\bibinfo {author} {\bibfnamefont {L.}~\bibnamefont
  {Rastelli}}\ and\ \bibinfo {author} {\bibfnamefont {X.}~\bibnamefont
  {Zhou}},\ }\bibfield  {title} {\bibinfo {title} {{How to Succeed at
  Holographic Correlators Without Really Trying}},\ }\href
  {https://doi.org/10.1007/JHEP04(2018)014} {\bibfield  {journal} {\bibinfo
  {journal} {JHEP}\ }\textbf {\bibinfo {volume} {2018}}\bibfield  {number}
  {\bibinfo  {number} { (04)},\ \bibinfo {pages} {014}},\ }\Eprint
  {https://arxiv.org/abs/1710.05923} {arXiv:1710.05923 [hep-th]} \BibitemShut
  {NoStop}%
%%CITATION = ARXIV:1710.05923;%%
\bibitem [{\citenamefont {Caron-Huot}\ and\ \citenamefont
  {Trinh}(2019)}]{Caron-Huot:2018kta}%
  \BibitemOpen
  \bibfield  {author} {\bibinfo {author} {\bibfnamefont {S.}~\bibnamefont
  {Caron-Huot}}\ and\ \bibinfo {author} {\bibfnamefont {A.-K.}\ \bibnamefont
  {Trinh}},\ }\bibfield  {title} {\bibinfo {title} {{All Tree-Level Correlators
  in AdS${}_5\times$S${}_5$ Supergravity: Hidden Ten-Dimensional Conformal
  Symmetry}},\ }\href {https://doi.org/10.1007/JHEP01(2019)196} {\bibfield
  {journal} {\bibinfo  {journal} {JHEP}\ }\textbf {\bibinfo {volume} {01}},\
  \bibinfo {pages} {196}},\ \Eprint {https://arxiv.org/abs/1809.09173}
  {arXiv:1809.09173 [hep-th]} \BibitemShut {NoStop}%
%%CITATION = ARXIV:1809.09173;%%
\bibitem [{Note2()}]{Note2}%
  \BibitemOpen
  \bibinfo {note} {Very recently, three-point functions of three giant
  gravitons were also computed holographically in \cite
  {Anempodistov:2026axv}}\BibitemShut {NoStop}%
\bibitem [{\citenamefont {Vescovi}(2021)}]{Vescovi:2021fjf}%
  \BibitemOpen
  \bibfield  {author} {\bibinfo {author} {\bibfnamefont {E.}~\bibnamefont
  {Vescovi}},\ }\bibfield  {title} {\bibinfo {title} {{Four-point function of
  determinant operators in $\mathcal{N}=4$ SYM}},\ }\href
  {https://doi.org/10.1103/PhysRevD.103.106001} {\bibfield  {journal} {\bibinfo
   {journal} {Phys. Rev. D}\ }\textbf {\bibinfo {volume} {103}},\ \bibinfo
  {pages} {106001} (\bibinfo {year} {2021})},\ \Eprint
  {https://arxiv.org/abs/2101.05117} {arXiv:2101.05117 [hep-th]} \BibitemShut
  {NoStop}%
\bibitem [{\citenamefont {Coronado}\ and\ \citenamefont
  {Komatsu}(2026)}]{CoronadoKomatsu2026}%
  \BibitemOpen
  \bibfield  {author} {\bibinfo {author} {\bibfnamefont {F.}~\bibnamefont
  {Coronado}}\ and\ \bibinfo {author} {\bibfnamefont {S.}~\bibnamefont
  {Komatsu}},\ }\bibfield  {title} {\bibinfo {title} {{Giant Gravitons and
  Ten-Dimensional Conformal Symmetry}},\ }\href@noop {} {\  (\bibinfo {year}
  {2026})},\ \Eprint {https://arxiv.org/abs/2612.44933} {arXiv:2612.44933
  [hep-th]} \BibitemShut {NoStop}%
\bibitem [{\citenamefont {Hijano}\ \emph {et~al.}(2016)\citenamefont {Hijano},
  \citenamefont {Kraus}, \citenamefont {Perlmutter},\ and\ \citenamefont
  {Snively}}]{Hijano:2015zsa}%
  \BibitemOpen
  \bibfield  {author} {\bibinfo {author} {\bibfnamefont {E.}~\bibnamefont
  {Hijano}}, \bibinfo {author} {\bibfnamefont {P.}~\bibnamefont {Kraus}},
  \bibinfo {author} {\bibfnamefont {E.}~\bibnamefont {Perlmutter}},\ and\
  \bibinfo {author} {\bibfnamefont {R.}~\bibnamefont {Snively}},\ }\bibfield
  {title} {\bibinfo {title} {{Witten Diagrams Revisited: The AdS Geometry of
  Conformal Blocks}},\ }\href {https://doi.org/10.1007/JHEP01(2016)146}
  {\bibfield  {journal} {\bibinfo  {journal} {JHEP}\ }\textbf {\bibinfo
  {volume} {2016}}\bibfield  {number} {\bibinfo  {number} { (01)},\ \bibinfo
  {pages} {146}},\ }\Eprint {https://arxiv.org/abs/1508.00501}
  {arXiv:1508.00501 [hep-th]} \BibitemShut {NoStop}%
%%CITATION = ARXIV:1508.00501;%%
\bibitem [{Note3()}]{Note3}%
  \BibitemOpen
  \bibinfo {note} {Since the bulk and D3-brane actions scale as $N^2$ and $N$,
  respectively, genuine multi-particle emission from a single vertex is
  suppressed at large $N$. The exchanges are therefore independent and
  exponentiate.}\BibitemShut {Stop}%
\bibitem [{\citenamefont {Nirschl}\ and\ \citenamefont
  {Osborn}(2005)}]{Nirschl:2004pa}%
  \BibitemOpen
  \bibfield  {author} {\bibinfo {author} {\bibfnamefont {M.}~\bibnamefont
  {Nirschl}}\ and\ \bibinfo {author} {\bibfnamefont {H.}~\bibnamefont
  {Osborn}},\ }\bibfield  {title} {\bibinfo {title} {{Superconformal Ward
  identities and their solution}},\ }\href
  {https://doi.org/10.1016/j.nuclphysb.2005.01.013} {\bibfield  {journal}
  {\bibinfo  {journal} {Nucl. Phys. B}\ }\textbf {\bibinfo {volume} {711}},\
  \bibinfo {pages} {409} (\bibinfo {year} {2005})},\ \Eprint
  {https://arxiv.org/abs/hep-th/0407060} {arXiv:hep-th/0407060} \BibitemShut
  {NoStop}%
\bibitem [{\citenamefont {Dolan}\ \emph {et~al.}(2004)\citenamefont {Dolan},
  \citenamefont {Gallot},\ and\ \citenamefont {Sokatchev}}]{Dolan:2004mu}%
  \BibitemOpen
  \bibfield  {author} {\bibinfo {author} {\bibfnamefont {F.~A.}\ \bibnamefont
  {Dolan}}, \bibinfo {author} {\bibfnamefont {L.}~\bibnamefont {Gallot}},\ and\
  \bibinfo {author} {\bibfnamefont {E.}~\bibnamefont {Sokatchev}},\ }\bibfield
  {title} {\bibinfo {title} {{On four-point functions of 1/2-BPS operators in
  general dimensions}},\ }\href {https://doi.org/10.1088/1126-6708/2004/09/056}
  {\bibfield  {journal} {\bibinfo  {journal} {JHEP}\ }\textbf {\bibinfo
  {volume} {2004}}\bibfield  {number} {\bibinfo  {number} { (09)},\ \bibinfo
  {pages} {056}},\ }\Eprint {https://arxiv.org/abs/hep-th/0405180}
  {arXiv:hep-th/0405180 [hep-th]} \BibitemShut {NoStop}%
%%CITATION = HEP-TH/0405180;%%
\bibitem [{\citenamefont {Eden}\ \emph {et~al.}(2001)\citenamefont {Eden},
  \citenamefont {Petkou}, \citenamefont {Schubert},\ and\ \citenamefont
  {Sokatchev}}]{Eden:2000bk}%
  \BibitemOpen
  \bibfield  {author} {\bibinfo {author} {\bibfnamefont {B.}~\bibnamefont
  {Eden}}, \bibinfo {author} {\bibfnamefont {A.~C.}\ \bibnamefont {Petkou}},
  \bibinfo {author} {\bibfnamefont {C.}~\bibnamefont {Schubert}},\ and\
  \bibinfo {author} {\bibfnamefont {E.}~\bibnamefont {Sokatchev}},\ }\bibfield
  {title} {\bibinfo {title} {{Partial nonrenormalization of the stress tensor
  four point function in N=4 SYM and AdS / CFT}},\ }\href
  {https://doi.org/10.1016/S0550-3213(01)00151-1} {\bibfield  {journal}
  {\bibinfo  {journal} {Nucl. Phys. B}\ }\textbf {\bibinfo {volume} {607}},\
  \bibinfo {pages} {191} (\bibinfo {year} {2001})},\ \Eprint
  {https://arxiv.org/abs/hep-th/0009106} {arXiv:hep-th/0009106} \BibitemShut
  {NoStop}%
\bibitem [{Note4()}]{Note4}%
  \BibitemOpen
  \bibinfo {note} {This identity follows from Heine's formula upon averaging
  over the azimuthal angle and using the addition theorem for Legendre
  polynomials \cite {DLMFformula}.}\BibitemShut {Stop}%
\bibitem [{Note5()}]{Note5}%
  \BibitemOpen
  \bibinfo {note} {Here the result is initially derived in a region where the
  integration contour is free of singularities and is understood elsewhere by
  analytic continuation of the two terms together.}\BibitemShut {Stop}%
\bibitem [{Note6()}]{Note6}%
  \BibitemOpen
  \bibinfo {note} {Here we take a natural flat-space limit with $\xi _+\to 1^+$
  and fixed $\varphi $, without a systematic derivation analogous to \cite
  {Okuda:2010ym,Penedones:2010ue,Chen:2025cod}.}\BibitemShut {Stop}%
\bibitem [{\citenamefont {Green}\ and\ \citenamefont
  {Gutperle}(1996)}]{Green:1996um}%
  \BibitemOpen
  \bibfield  {author} {\bibinfo {author} {\bibfnamefont {M.~B.}\ \bibnamefont
  {Green}}\ and\ \bibinfo {author} {\bibfnamefont {M.}~\bibnamefont
  {Gutperle}},\ }\bibfield  {title} {\bibinfo {title} {{Light cone
  supersymmetry and d-branes}},\ }\href
  {https://doi.org/10.1016/0550-3213(96)00352-5} {\bibfield  {journal}
  {\bibinfo  {journal} {Nucl. Phys. B}\ }\textbf {\bibinfo {volume} {476}},\
  \bibinfo {pages} {484} (\bibinfo {year} {1996})},\ \Eprint
  {https://arxiv.org/abs/hep-th/9604091} {arXiv:hep-th/9604091} \BibitemShut
  {NoStop}%
\bibitem [{\citenamefont {Sheikh~Jabbari}(1998)}]{SheikhJabbari:1997cv}%
  \BibitemOpen
  \bibfield  {author} {\bibinfo {author} {\bibfnamefont {M.~M.}\ \bibnamefont
  {Sheikh~Jabbari}},\ }\bibfield  {title} {\bibinfo {title} {{Classification of
  different branes at angles}},\ }\href
  {https://doi.org/10.1016/S0370-2693(97)01550-5} {\bibfield  {journal}
  {\bibinfo  {journal} {Phys. Lett. B}\ }\textbf {\bibinfo {volume} {420}},\
  \bibinfo {pages} {279} (\bibinfo {year} {1998})},\ \Eprint
  {https://arxiv.org/abs/hep-th/9710121} {arXiv:hep-th/9710121} \BibitemShut
  {NoStop}%
\bibitem [{\citenamefont {Gomez-Reino}\ and\ \citenamefont
  {Zavala}(2002)}]{Gomez-Reino:2002yja}%
  \BibitemOpen
  \bibfield  {author} {\bibinfo {author} {\bibfnamefont {M.}~\bibnamefont
  {Gomez-Reino}}\ and\ \bibinfo {author} {\bibfnamefont {I.}~\bibnamefont
  {Zavala}},\ }\bibfield  {title} {\bibinfo {title} {{Recombination of
  intersecting D-branes and cosmological inflation}},\ }\href
  {https://doi.org/10.1088/1126-6708/2002/09/020} {\bibfield  {journal}
  {\bibinfo  {journal} {JHEP}\ }\textbf {\bibinfo {volume} {2002}}\bibfield
  {number} {\bibinfo  {number} { (09)},\ \bibinfo {pages} {020}},\ }\Eprint
  {https://arxiv.org/abs/hep-th/0207278} {arXiv:hep-th/0207278} \BibitemShut
  {NoStop}%
\bibitem [{Note7()}]{Note7}%
  \BibitemOpen
  \bibinfo {note} {The details of this more technical derivation will be
  presented in a separate publication.}\BibitemShut {Stop}%
\bibitem [{\citenamefont {Alday}\ \emph {et~al.}(2026)\citenamefont {Alday},
  \citenamefont {Virally},\ and\ \citenamefont {Zhou}}]{Alday:2026frs}%
  \BibitemOpen
  \bibfield  {author} {\bibinfo {author} {\bibfnamefont {L.~F.}\ \bibnamefont
  {Alday}}, \bibinfo {author} {\bibfnamefont {C.}~\bibnamefont {Virally}},\
  and\ \bibinfo {author} {\bibfnamefont {X.}~\bibnamefont {Zhou}},\ }\href@noop
  {} {\bibinfo {title} {{Form Factors in AdS from the Worldsheet}}} (\bibinfo
  {year} {2026}),\ \Eprint {https://arxiv.org/abs/2611.06679} {arXiv:2611.06679
  [hep-th]} \BibitemShut {NoStop}%
\bibitem [{\citenamefont {Jiang}\ \emph {et~al.}(2024)\citenamefont {Jiang},
  \citenamefont {Wu},\ and\ \citenamefont {Zhang}}]{Jiang:2023uut}%
  \BibitemOpen
  \bibfield  {author} {\bibinfo {author} {\bibfnamefont {Y.}~\bibnamefont
  {Jiang}}, \bibinfo {author} {\bibfnamefont {Y.}~\bibnamefont {Wu}},\ and\
  \bibinfo {author} {\bibfnamefont {Y.}~\bibnamefont {Zhang}},\ }\bibfield
  {title} {\bibinfo {title} {{Giant correlators at quantum level}},\ }\href
  {https://doi.org/10.1007/JHEP05(2024)345} {\bibfield  {journal} {\bibinfo
  {journal} {JHEP}\ }\textbf {\bibinfo {volume} {2024}}\bibfield  {number}
  {\bibinfo  {number} { (05)},\ \bibinfo {pages} {345}},\ }\Eprint
  {https://arxiv.org/abs/2311.16791} {arXiv:2311.16791 [hep-th]} \BibitemShut
  {NoStop}%
\bibitem [{\citenamefont {Wu}\ \emph {et~al.}(2026)\citenamefont {Wu},
  \citenamefont {Jiang}, \citenamefont {Liu},\ and\ \citenamefont
  {Zhang}}]{Wu:2025ott}%
  \BibitemOpen
  \bibfield  {author} {\bibinfo {author} {\bibfnamefont {Y.}~\bibnamefont
  {Wu}}, \bibinfo {author} {\bibfnamefont {Y.}~\bibnamefont {Jiang}}, \bibinfo
  {author} {\bibfnamefont {C.}~\bibnamefont {Liu}},\ and\ \bibinfo {author}
  {\bibfnamefont {Y.}~\bibnamefont {Zhang}},\ }\bibfield  {title} {\bibinfo
  {title} {{All giant graviton two-point functions at two-loops}},\ }\href
  {https://doi.org/10.1007/JHEP03(2026)097} {\bibfield  {journal} {\bibinfo
  {journal} {JHEP}\ }\textbf {\bibinfo {volume} {2026}}\bibfield  {number}
  {\bibinfo  {number} { (03)},\ \bibinfo {pages} {097}},\ }\Eprint
  {https://arxiv.org/abs/2509.23161} {arXiv:2509.23161 [hep-th]} \BibitemShut
  {NoStop}%
\bibitem [{\citenamefont {He}\ \emph {et~al.}(2026)\citenamefont {He},
  \citenamefont {Shi}, \citenamefont {Tang},\ and\ \citenamefont
  {Wen}}]{He:2026ios}%
  \BibitemOpen
  \bibfield  {author} {\bibinfo {author} {\bibfnamefont {S.}~\bibnamefont
  {He}}, \bibinfo {author} {\bibfnamefont {C.}~\bibnamefont {Shi}}, \bibinfo
  {author} {\bibfnamefont {Y.}~\bibnamefont {Tang}},\ and\ \bibinfo {author}
  {\bibfnamefont {C.}~\bibnamefont {Wen}},\ }\bibfield  {title} {\bibinfo
  {title} {{Bootstrapping giant graviton correlators}},\ }\href
  {https://doi.org/10.1103/9nr9-5y4f} {\bibfield  {journal} {\bibinfo
  {journal} {Phys. Rev. D}\ }\textbf {\bibinfo {volume} {114}},\ \bibinfo
  {pages} {046029} (\bibinfo {year} {2026})},\ \Eprint
  {https://arxiv.org/abs/2605.14281} {arXiv:2605.14281 [hep-th]} \BibitemShut
  {NoStop}%
\bibitem [{\citenamefont {Chen}\ \emph
  {et~al.}(2026{\natexlab{d}})\citenamefont {Chen}, \citenamefont {Huang},\
  and\ \citenamefont {Zhou}}]{Chen:2026zzk}%
  \BibitemOpen
  \bibfield  {author} {\bibinfo {author} {\bibfnamefont {Q.}~\bibnamefont
  {Chen}}, \bibinfo {author} {\bibfnamefont {Z.}~\bibnamefont {Huang}},\ and\
  \bibinfo {author} {\bibfnamefont {X.}~\bibnamefont {Zhou}},\ }\bibfield
  {title} {\bibinfo {title} {{Negative rank relations for giant graviton
  correlators}},\ }\href {https://doi.org/10.1007/JHEP12(2026)006} {\bibfield
  {journal} {\bibinfo  {journal} {JHEP}\ }\textbf {\bibinfo {volume}
  {2026}}\bibfield  {number} {\bibinfo  {number} { (12)},\ \bibinfo {pages}
  {006}},\ }\Eprint {https://arxiv.org/abs/2609.25846} {arXiv:2609.25846
  [hep-th]} \BibitemShut {NoStop}%
\bibitem [{\citenamefont {Jiang}\ \emph {et~al.}(2020)\citenamefont {Jiang},
  \citenamefont {Komatsu},\ and\ \citenamefont {Vescovi}}]{Jiang:2019xdz}%
  \BibitemOpen
  \bibfield  {author} {\bibinfo {author} {\bibfnamefont {Y.}~\bibnamefont
  {Jiang}}, \bibinfo {author} {\bibfnamefont {S.}~\bibnamefont {Komatsu}},\
  and\ \bibinfo {author} {\bibfnamefont {E.}~\bibnamefont {Vescovi}},\
  }\bibfield  {title} {\bibinfo {title} {{Structure constants in $ \mathcal{N}
  $ = 4 SYM at finite coupling as worldsheet g-function}},\ }\href
  {https://doi.org/10.1007/JHEP07(2020)037} {\bibfield  {journal} {\bibinfo
  {journal} {JHEP}\ }\textbf {\bibinfo {volume} {2020}}\bibfield  {number}
  {\bibinfo  {number} { (07)},\ \bibinfo {pages} {037}},\ }\Eprint
  {https://arxiv.org/abs/1906.07733} {arXiv:1906.07733 [hep-th]} \BibitemShut
  {NoStop}%
\bibitem [{\citenamefont {Jiang}\ \emph {et~al.}(2019)\citenamefont {Jiang},
  \citenamefont {Komatsu},\ and\ \citenamefont {Vescovi}}]{Jiang:2019zig}%
  \BibitemOpen
  \bibfield  {author} {\bibinfo {author} {\bibfnamefont {Y.}~\bibnamefont
  {Jiang}}, \bibinfo {author} {\bibfnamefont {S.}~\bibnamefont {Komatsu}},\
  and\ \bibinfo {author} {\bibfnamefont {E.}~\bibnamefont {Vescovi}},\
  }\bibfield  {title} {\bibinfo {title} {{Exact Three-Point Functions of
  Determinant Operators in Planar $N=4$ Supersymmetric Yang-Mills Theory}},\
  }\href {https://doi.org/10.1103/PhysRevLett.123.191601} {\bibfield  {journal}
  {\bibinfo  {journal} {Phys. Rev. Lett.}\ }\textbf {\bibinfo {volume} {123}},\
  \bibinfo {pages} {191601} (\bibinfo {year} {2019})},\ \Eprint
  {https://arxiv.org/abs/1907.11242} {arXiv:1907.11242 [hep-th]} \BibitemShut
  {NoStop}%
\bibitem [{\citenamefont {He}\ and\ \citenamefont {Jiang}(2026)}]{He:2026onf}%
  \BibitemOpen
  \bibfield  {author} {\bibinfo {author} {\bibfnamefont {M.}~\bibnamefont
  {He}}\ and\ \bibinfo {author} {\bibfnamefont {Y.}~\bibnamefont {Jiang}},\
  }\bibfield  {title} {\bibinfo {title} {{Universal Scaling Function for
  Giant-Graviton Operator Product Expansion Coefficients}},\ }\href
  {https://doi.org/10.1103/wybf-r4gm} {\bibfield  {journal} {\bibinfo
  {journal} {Phys. Rev. Lett.}\ }\textbf {\bibinfo {volume} {137}},\ \bibinfo
  {pages} {211602} (\bibinfo {year} {2026})},\ \Eprint
  {https://arxiv.org/abs/2607.21472} {arXiv:2607.21472 [hep-th]} \BibitemShut
  {NoStop}%
\bibitem [{\citenamefont {Georgoudis}(2026)}]{Georgoudis:2026flq}%
  \BibitemOpen
  \bibfield  {author} {\bibinfo {author} {\bibfnamefont {A.}~\bibnamefont
  {Georgoudis}},\ }\bibfield  {title} {\bibinfo {title} {{Large-Spin Structure
  Constants of $\mathcal N=4$ SYM at Any Coupling}},\ }\href@noop {} {\
  (\bibinfo {year} {2026})},\ \Eprint {https://arxiv.org/abs/2611.38154}
  {arXiv:2611.38154 [hep-th]} \BibitemShut {NoStop}%
\bibitem [{\citenamefont {Brown}\ \emph {et~al.}(2024)\citenamefont {Brown},
  \citenamefont {Galvagno},\ and\ \citenamefont {Wen}}]{Brown:2024tru}%
  \BibitemOpen
  \bibfield  {author} {\bibinfo {author} {\bibfnamefont {A.}~\bibnamefont
  {Brown}}, \bibinfo {author} {\bibfnamefont {F.}~\bibnamefont {Galvagno}},\
  and\ \bibinfo {author} {\bibfnamefont {C.}~\bibnamefont {Wen}},\ }\bibfield
  {title} {\bibinfo {title} {{Exact results for giant graviton four-point
  correlators}},\ }\href {https://doi.org/10.1007/JHEP07(2024)049} {\bibfield
  {journal} {\bibinfo  {journal} {JHEP}\ }\textbf {\bibinfo {volume}
  {2024}}\bibfield  {number} {\bibinfo  {number} { (07)},\ \bibinfo {pages}
  {049}},\ }\Eprint {https://arxiv.org/abs/2403.17263} {arXiv:2403.17263
  [hep-th]} \BibitemShut {NoStop}%
\bibitem [{\citenamefont {Brown}\ \emph {et~al.}(2025)\citenamefont {Brown},
  \citenamefont {Dorigoni}, \citenamefont {Galvagno},\ and\ \citenamefont
  {Wen}}]{Brown:2025huy}%
  \BibitemOpen
  \bibfield  {author} {\bibinfo {author} {\bibfnamefont {A.}~\bibnamefont
  {Brown}}, \bibinfo {author} {\bibfnamefont {D.}~\bibnamefont {Dorigoni}},
  \bibinfo {author} {\bibfnamefont {F.}~\bibnamefont {Galvagno}},\ and\
  \bibinfo {author} {\bibfnamefont {C.}~\bibnamefont {Wen}},\ }\bibfield
  {title} {\bibinfo {title} {{Universality of giant graviton correlators}},\
  }\href {https://doi.org/10.1007/JHEP11(2025)034} {\bibfield  {journal}
  {\bibinfo  {journal} {JHEP}\ }\textbf {\bibinfo {volume} {2025}}\bibfield
  {number} {\bibinfo  {number} { (11)},\ \bibinfo {pages} {034}},\ }\Eprint
  {https://arxiv.org/abs/2508.15657} {arXiv:2508.15657 [hep-th]} \BibitemShut
  {NoStop}%
\bibitem [{\citenamefont {Brown}\ \emph {et~al.}(2026)\citenamefont {Brown},
  \citenamefont {Dorigoni},\ and\ \citenamefont {Wen}}]{Brown:2026dhy}%
  \BibitemOpen
  \bibfield  {author} {\bibinfo {author} {\bibfnamefont {A.}~\bibnamefont
  {Brown}}, \bibinfo {author} {\bibfnamefont {D.}~\bibnamefont {Dorigoni}},\
  and\ \bibinfo {author} {\bibfnamefont {C.}~\bibnamefont {Wen}},\ }\bibfield
  {title} {\bibinfo {title} {{Giant Graviton Integrated Correlators at Finite
  Coupling and All Orders in 1/N}},\ }\href {https://doi.org/10.1103/15r8-grqb}
  {\bibfield  {journal} {\bibinfo  {journal} {Phys. Rev. Lett.}\ }\textbf
  {\bibinfo {volume} {137}},\ \bibinfo {pages} {101601} (\bibinfo {year}
  {2026})},\ \Eprint {https://arxiv.org/abs/2603.20083} {arXiv:2603.20083
  [hep-th]} \BibitemShut {NoStop}%
\bibitem [{\citenamefont {Ceplak}\ \emph {et~al.}(2026)\citenamefont {Ceplak},
  \citenamefont {Holguin}, \citenamefont {Kawai},\ and\ \citenamefont
  {Weng}}]{Ceplak:2026amv}%
  \BibitemOpen
  \bibfield  {author} {\bibinfo {author} {\bibfnamefont {N.}~\bibnamefont
  {Ceplak}}, \bibinfo {author} {\bibfnamefont {A.}~\bibnamefont {Holguin}},
  \bibinfo {author} {\bibfnamefont {H.}~\bibnamefont {Kawai}},\ and\ \bibinfo
  {author} {\bibfnamefont {W.~W.}\ \bibnamefont {Weng}},\ }\href@noop {}
  {\bibinfo {title} {{On the universality of giant correlators}}} (\bibinfo
  {year} {2026}),\ \Eprint {https://arxiv.org/abs/2612.11912} {arXiv:2612.11912
  [hep-th]} \BibitemShut {NoStop}%
\bibitem [{\citenamefont {Anempodistov}\ \emph {et~al.}(2026)\citenamefont
  {Anempodistov}, \citenamefont {Holguin},\ and\ \citenamefont
  {Kazakov}}]{Anempodistov:2026axv}%
  \BibitemOpen
  \bibfield  {author} {\bibinfo {author} {\bibfnamefont {P.}~\bibnamefont
  {Anempodistov}}, \bibinfo {author} {\bibfnamefont {A.}~\bibnamefont
  {Holguin}},\ and\ \bibinfo {author} {\bibfnamefont {V.}~\bibnamefont
  {Kazakov}},\ }\bibfield  {title} {\bibinfo {title} {{Giant three-point
  functions from supersymmetric D3-branes}},\ }\href@noop {} {\  (\bibinfo
  {year} {2026})},\ \Eprint {https://arxiv.org/abs/2612.22957}
  {arXiv:2612.22957 [hep-th]} \BibitemShut {NoStop}%
\bibitem [{DLM()}]{DLMFformula}%
  \BibitemOpen
  \href@noop {} {\bibinfo {title} {{{NIST} Digital Library of Mathematical
  Functions}}},\ \bibinfo {howpublished}
  {Eqs.~\href{https://dlmf.nist.gov/14.28.E2}{(14.28.2)} and
  \href{https://dlmf.nist.gov/14.18.E2}{(14.18.2)}}\BibitemShut {NoStop}%
\bibitem [{\citenamefont {Okuda}\ and\ \citenamefont
  {Penedones}(2011)}]{Okuda:2010ym}%
  \BibitemOpen
  \bibfield  {author} {\bibinfo {author} {\bibfnamefont {T.}~\bibnamefont
  {Okuda}}\ and\ \bibinfo {author} {\bibfnamefont {J.}~\bibnamefont
  {Penedones}},\ }\bibfield  {title} {\bibinfo {title} {{String scattering in
  flat space and a scaling limit of Yang-Mills correlators}},\ }\href
  {https://doi.org/10.1103/PhysRevD.83.086001} {\bibfield  {journal} {\bibinfo
  {journal} {Phys. Rev. D}\ }\textbf {\bibinfo {volume} {83}},\ \bibinfo
  {pages} {086001} (\bibinfo {year} {2011})},\ \Eprint
  {https://arxiv.org/abs/1002.2641} {arXiv:1002.2641 [hep-th]} \BibitemShut
  {NoStop}%
\bibitem [{\citenamefont {Penedones}(2011)}]{Penedones:2010ue}%
  \BibitemOpen
  \bibfield  {author} {\bibinfo {author} {\bibfnamefont {J.}~\bibnamefont
  {Penedones}},\ }\bibfield  {title} {\bibinfo {title} {{Writing CFT
  correlation functions as AdS scattering amplitudes}},\ }\href
  {https://doi.org/10.1007/JHEP03(2011)025} {\bibfield  {journal} {\bibinfo
  {journal} {JHEP}\ }\textbf {\bibinfo {volume} {2011}}\bibfield  {number}
  {\bibinfo  {number} { (03)},\ \bibinfo {pages} {025}},\ }\Eprint
  {https://arxiv.org/abs/1011.1485} {arXiv:1011.1485 [hep-th]} \BibitemShut
  {NoStop}%
%%CITATION = ARXIV:1011.1485;%%
\bibitem [{\citenamefont {Chen}\ \emph
  {et~al.}(2025{\natexlab{b}})\citenamefont {Chen}, \citenamefont {Tao},\ and\
  \citenamefont {Zhou}}]{Chen:2025cod}%
  \BibitemOpen
  \bibfield  {author} {\bibinfo {author} {\bibfnamefont {Q.}~\bibnamefont
  {Chen}}, \bibinfo {author} {\bibfnamefont {Y.-X.}\ \bibnamefont {Tao}},\ and\
  \bibinfo {author} {\bibfnamefont {X.}~\bibnamefont {Zhou}},\ }\bibfield
  {title} {\bibinfo {title} {{Notes on flat-space limit of holographic defect
  correlators in position space}},\ }\href
  {https://doi.org/10.1007/JHEP11(2025)123} {\bibfield  {journal} {\bibinfo
  {journal} {JHEP}\ }\textbf {\bibinfo {volume} {2025}}\bibfield  {number}
  {\bibinfo  {number} { (11)},\ \bibinfo {pages} {123}},\ }\Eprint
  {https://arxiv.org/abs/2507.14421} {arXiv:2507.14421 [hep-th]} \BibitemShut
  {NoStop}%
\end{thebibliography}%

\clearpage
\onecolumngrid
\begin{center}
\large\bfseries Supplemental Material
\end{center}
\setcounter{section}{0}
\setcounter{subsection}{0}
\setcounter{equation}{0}
\setcounter{figure}{0}
\setcounter{table}{0}
\renewcommand{\thesection}{S\arabic{section}}
\renewcommand{\thesubsection}{\thesection.\arabic{subsection}}
\renewcommand{\theequation}{S\arabic{equation}}
\renewcommand{\thefigure}{S\arabic{figure}}
\renewcommand{\thetable}{S\arabic{table}}
\renewcommand{\theHsection}{S\arabic{section}}
\renewcommand{\theHsubsection}{\theHsection.\arabic{subsection}}
\renewcommand{\theHequation}{S\arabic{equation}}
\renewcommand{\theHfigure}{S\arabic{figure}}
\renewcommand{\theHtable}{S\arabic{table}}
\setcounter{secnumdepth}{2}
\allowdisplaybreaks[2]

\section{Short superconformal blocks}

The complete short superconformal blocks are known from \cite{Nirschl:2004pa,Dolan:2004mu}, and can be rewritten as (\ref{calB2m}) and (\ref{hmab}) using standard hypergeometric identities and the recurrence relations for Legendre functions. Note that the derivatives in (\ref{diffopD}) do not act on $r$. Summing the relation between $\mathcal B_{2m}$ and $\mathcal B_{2m+2}$ up to $m=L-1$, we obtain
\begin{equation}\label{S:cutoff}
\sum_{m=1}^L\frac{2}{m}\mathcal B_{2m}=\mathcal B_2+\frac{\mathcal B_{2L}}{L}+\mathscr D\sum_{m=1}^{L-1}\frac{2m+1}{m(m+1)}
Q_m(a)Q_m(\bar a)P_m(b)P_m(\bar b)\;,
\end{equation}
where the term $\mathcal{B}_{2L}/L$ vanishes in the $L\to\infty$ limit. Subtracting the $m=0$ term from \eqref{eq:heine} and integrating, we get
\begin{equation}\label{S:Phiseries}
\Phi_{ab}(t)=-(1-t^2)\sum_{m=1}^\infty
\frac{2m+1}{m(m+1)}Q_m(a)P_m(b)P'_m(t)\;.
\end{equation}
The subtraction of $Q_0(a)$ ensures $\Phi_{ab}(\pm1)=0$.
Substituting two copies of \eqref{S:Phiseries} into \eqref{exactTheta}
and using the orthogonality relation in \eqref{Legendreid}, we recover the integral representation.

\section{Evaluation of the resummed exponent}

We first give the closed-form expression for the resummed exponent and then derive the integral representation
\eqref{Thetalogint}, in which the free contribution and
the superconformal Ward factor become manifest.

\subsection{Closed form of the resummed exponent}

The resummed exponent \eqref{exactTheta} can be expressed in terms
of Carlson's symmetric elliptic functions. Using the variables
introduced in the Letter, we define
\begin{equation}
X_\pm=\frac{\xi_+^2-\xi_-^2}{\xi_+^2-\eta_\pm^2}\;,\qquad
\rho=1-\kappa\;.
\end{equation}
The result is
\begin{equation}\label{S:elliptic}
\Theta=\log f_0-\frac{2\kappa}{\sqrt{(\xi_+^2-\eta_+^2)(\xi_+^2-\eta_-^2)}}\left[w_0\mathcal C(0)+w_1\mathcal C(1)+w_\rho\mathcal C(\rho)\right]\;,
\end{equation}
where
\begin{equation}
\mathcal C(s)=
\frac{\xi_+^2}{\xi_+^2-s}R_F(X_+,X_-,1)-\frac{s(\xi_+^2-\xi_-^2)}{3(\xi_+^2-s)^2}
R_J\left(X_+,X_-,1,\frac{\xi_+^2-\xi_-^2}{\xi_+^2-s}\right)\;,
\end{equation}
and
\begin{equation}
w_0=-\frac{\omega}{\rho}\;,\qquad
w_1=\frac{p(1)}{\kappa}\;,\qquad
w_\rho=1-w_0-w_1\;.
\end{equation}
Here $R_F$ and $R_J$ are Carlson's symmetric elliptic
integrals, defined by
\begin{equation}
R_F(x,y,z)=\frac12\int_0^\infty
\frac{dt}{\sqrt{(t+x)(t+y)(t+z)}}\;,\quad
R_J(x,y,z,p)=\frac32\int_0^\infty
\frac{dt}{(t+p)\sqrt{(t+x)(t+y)(t+z)}}\;.
\end{equation}
The expression is initially defined on a regular real branch
and extended by analytic continuation. Degenerate cases are
understood by taking the corresponding limits.

\subsection{The regulated elliptic integral}
We evaluate the action of $\mathscr D$ in \eqref{exactTheta}.
We set $\Delta_1=\Delta_{ab}(t)$, $\Delta_2=\Delta_{\bar a\bar b}(t)$,
and $y=\sqrt{\Delta_1\Delta_2}$. Besides \eqref{derivativePhiab}, we also use
\begin{equation}\label{S:Bder}
(b^2-1)\partial_b\Phi_{ab}(t)
=\frac{a-bt}{\sqrt{\Delta_1}}-1\;,
\end{equation}
and the analogous barred identities. Terms leaving an undifferentiated
$\Phi$ are integrated by parts with
\begin{equation}\label{S:ibp}
\frac{d}{dt}\frac{t-ab}{\sqrt{\Delta_1}}=-\frac{(a^2-1)(b^2-1)}{\Delta_1^{3/2}}\;.
\end{equation}
There are no contributions at the boundary because $\Phi_{ab}(\pm1)=0$.

For compactness, we denote the right-hand sides of the first equation in \eqref{derivativePhiab} and of \eqref{S:Bder} by $A_1(t),B_1(t)$, and their barred counterparts by $A_2(t),B_2(t)$. The result is
\begin{equation}\label{S:raw}
\Theta=\mathcal B_2+\frac12\int_{-1}^1dt\,\Bigg\{
\frac{A_1A_2+B_1B_2+r(A_1B_2+B_1A_2)}{1-t^2}-(r+1)\left[\frac{2t-ab-\bar a\bar b}{y}-Q_0(\bar a)\frac{t-ab}{\sqrt{\Delta_1}}-Q_0(a)\frac{t-\bar a\bar b}{\sqrt{\Delta_2}}\right]\Bigg\}\,.
\end{equation}
Expanding the integrand in \eqref{S:raw}, we collect all terms proportional to $1/y=1/\sqrt{\Delta_1\Delta_2}$ and denote their coefficient by $E(t)$.
To integrate $E(t)/y(t)$ separately, we subtract its poles  at $t=\pm1$ and denote the result by $\mathscr E(t)$. Writing $u_+=(a-b)(\bar a-\bar b)$ and $u_-=(a+b)(\bar a+\bar b)$, we obtain
\begin{equation}\label{S:E}
E(t)=-2(r+1)t+\frac{(r-1)u_+}{t-1}
+\frac{(r+1)u_-}{t+1}\;,\quad\quad
\mathscr E(t)=\frac{E(t)}{y(t)}-\frac{r-1}{t-1}-\frac{r+1}{t+1}\;.
\end{equation}
Since $y(\pm 1)=u_\pm$, $\mathscr E(t)$
is regular at both endpoints. For the remaining terms we use
\begin{equation}\label{S:jint}
\int_{-1}^1\frac{(a-b)/\sqrt{\Delta_1}-1}{t-1}\,dt=\log\frac{a^2-1}{(a-b)^2}\;,\qquad
\int_{-1}^1\frac{(a+b)/\sqrt{\Delta_1}-1}{t+1}\,dt=\log\frac{(a+b)^2}{a^2-1}\;.
\end{equation}
Using also $\int_{-1}^1dt/\sqrt{\Delta_1}=2Q_0(a)$ and
$\int_{-1}^1(t-ab)dt/\sqrt{\Delta_1}=-2b$, we find that $\mathcal{B}_2$ in \eqref{S:raw} is cancelled and we get 
\begin{equation}\label{S:split}
\Theta=\log\frac{(a^2-1)(\bar a^2-1)u_+^{r-1}}{u_-^{r+1}}
+\tfrac12\int_{-1}^1\mathscr E(t)\,dt\;.
\end{equation}

\subsection{Change of variables in the elliptic integral}

Let us now make the change of variables \eqref{dtydx2Y} in
\eqref{S:split}. From \eqref{xiEtaDef} we have
\begin{equation}\label{S:Qpairs}
\begin{aligned}
(1-\xi_+^2x)(1-\xi_-^2x)&=1-(1+a\bar a)x+\tfrac14(a+\bar a)^2x^2\;,\\
(1-\eta_+^2x)(1-\eta_-^2x)&=1-(1+b\bar b)x+\tfrac14(b+\bar b)^2x^2\;.
\end{aligned}
\end{equation}
Using these expressions for the two factors of $Q(x)$, one can
check that
\begin{equation}\label{S:mapy}
y=2Y\frac{dt}{dx}
=\frac{(x-1)Q'-2Q-(2\omega x^2-4\omega x-\chi)Y}{(x-1)^2}
\end{equation}
satisfies $y^2=\Delta_1\Delta_2$.

Let us introduce $t_\pm=t(x,\pm\sqrt Q)$. As $t$ goes from $-1$ to $1$,
$x$ runs from $0$ to $\xi_+^{-2}$ along the $t_+$ branch and
back to $0$ along the $t_-$ branch. For the term $E(t)\,dt/y$
in \eqref{S:E}, the change of sign of $Y$ in $dt/y=dx/(2Y)$
compensates for the reversal of the integration limits. We thus
get the average of $E(t_+)$ and $E(t_-)$. For the subtraction
terms $dt/(t\mp1)=d\log(t\mp1)$, we get instead the logarithmic
derivatives of the ratios
\begin{equation}\label{S:K}
\frac{t_+\mp1}{t_-\mp1}=\frac{K_\pm+\sqrt Q}{K_\pm-\sqrt Q}\;,
\qquad K_\pm(x)=\pm(1-x)-\tfrac12\chi x-\omega x^2\;.
\end{equation}
It is convenient to write
\begin{equation}\label{S:J}
\frac{d}{dx}\log\frac{F+\sqrt Q}{F-\sqrt Q}
=\frac{\mathscr J_F}{\sqrt Q}\;,\qquad
\mathscr J_F=\frac{FQ'-2F'Q}{F^2-Q}
=2F'-F\frac{d}{dx}\log(F^2-Q)\;.
\end{equation}
Putting everything together, we find
\begin{equation}\label{S:transformed}
\int_{-1}^1\mathscr E(t)\,dt
=\int_0^{\xi_+^{-2}}\frac{\mathscr G(x)}{\sqrt{Q(x)}}\,dx\;,
\end{equation}
where
\begin{equation}\label{S:G}
\mathscr G(x)=\frac{E(t_+)+E(t_-)}2
-(r-1)\mathscr J_{K_+}-(r+1)\mathscr J_{K_-}\;.
\end{equation}

To evaluate the average in \eqref{S:G}, we use
\begin{equation}\label{S:Kfactor}
K_\pm^2-Q=x(x-1)(k_\pm x-u_\pm)\;,\qquad k_\pm=e_3+\omega(\chi\pm2)\;.
\end{equation}
Substituting $t_\pm$ into \eqref{S:E}, we obtain
\begin{equation}\label{S:average}
\frac{E(t_+)+E(t_-)}2=\frac{(r+1)x(\chi+2\omega x)}{x-1}+\frac{(r-1)u_+K_+}{x(k_+x-u_+)}+\frac{(r+1)u_-K_-}{x(k_-x-u_-)}\;.
\end{equation}
Notice that to cancel the poles at $k_\pm x=u_\pm$ we need only to reverse the signs of the last two terms in \eqref{S:G}. By \eqref{S:J} and \eqref{S:Kfactor}, we have
\begin{equation*}
\frac{u_\pm K_\pm}{x(k_\pm x-u_\pm)}+\mathscr J_{K_\pm}=2K_\pm'-\left(\frac2x+\frac1{x-1}\right)K_\pm\;.
\end{equation*}
We can do this by adding total derivatives to the integrand.
Restoring the factor of $1/2$ in \eqref{S:split}, we find
\begin{equation}\label{S:weighted}
\frac{\mathscr G}{2}+(r-1)\mathscr J_{K_+}+(r+1)\mathscr J_{K_-}=\frac2x+2\omega x-\frac{1-\tfrac{T}{2}x-\omega x^2}{1-x}\;,
\end{equation}
where we used $T-2+(2r+1)\chi+4(r+1)\omega=0$, which follows
from \eqref{defr}. We recognize the numerator of the last term as $p(x)$ in
\eqref{d0d1pLambda}. This suggests adding one more total derivative.
By \eqref{pQLambda}, we get
\begin{equation*}
\mathscr J_p=2p'-p\left(\frac2x+\frac{\Lambda'}{\Lambda}\right)=-\frac2x-2\omega x-p\frac{\Lambda'}{\Lambda}\;.
\end{equation*}
Adding $\mathscr J_p$ to both sides of \eqref{S:weighted} cancels
the first two terms on the right. Using $\Lambda+(1-x)\Lambda'=d_1$
and \eqref{S:J}, we finally obtain
\begin{equation}\label{S:exactdiff}
\frac{\mathscr G}{2\sqrt Q}
=-\frac{d_1p}{(1-x)\Lambda\sqrt Q}-\frac{d}{dx}\log\left[\left(\frac{K_++\sqrt Q}{K_+-\sqrt Q}\right)^{r-1}\left(\frac{K_-+\sqrt Q}{K_--\sqrt Q}\right)^{r+1}\frac{p+\sqrt Q}{p-\sqrt Q}\right]\;.
\end{equation}

We take the logarithm to vanish at $x=\xi_+^{-2}$, where $Q=0$,
and continue it along the integration contour. As $x\to0$, we have
\begin{equation}\label{S:endpoints}
\frac{K_++\sqrt Q}{K_+-\sqrt Q}\sim\frac4{u_+x}\;,\qquad
\frac{K_-+\sqrt Q}{K_--\sqrt Q}\sim\frac{u_-x}{4}\;,\qquad
\frac{p+\sqrt Q}{p-\sqrt Q}\sim\frac{16}{d_0x^2}\;.
\end{equation}
The powers of $x$ cancel, giving a boundary contribution
$\log[u_-^{r+1}/(d_0u_+^{r-1})]$. Adding this to the logarithm
in \eqref{S:split}, we see that the factors of $u_\pm$ cancel as
well. Since $(a^2-1)(\bar a^2-1)=(\xi_+^2-\xi_-^2)^2$, we recover
\eqref{Thetalogint}.

Finally, to identify the free correlator and the $R$ factor,
it is useful to write
\begin{equation}\label{S:d0d1}
\begin{aligned}
d_0&=\big[(a+1)(\bar a+1)-(b+1)(\bar b+1)\big]
      \big[(a-1)(\bar a-1)-(b-1)(\bar b-1)\big]\;,\\
d_1&=(a-b)(a-\bar b)(\bar a-b)(\bar a-\bar b)\;.
\end{aligned}
\end{equation}

\section{Geometry of the conformal four-spheres}

Let us explain the choice of frames made below \eqref{CGdef}. We use conformally flat coordinates $X=(x,y)\in\mathbb{R}^4\oplus\mathbb{R}^6$ for $\mathrm{AdS}_5\times \mathrm{S}^5$, where $|y|$ is the Poincaré radial coordinate and $y/|y|$ parametrizes the internal $\mathrm{S}^5$. A D3-brane wrapping an AdS geodesic and an internal $\mathrm{S}^3$ can then be parametrized by
\begin{equation}\label{S:worldvolume}
X(s,n)=\bigl(x_{\rm ctr}+\rho\tanh s\,\hat e,\,\rho\operatorname{sech}s\,n\bigr),\qquad n\in \mathrm{S}^3\;.
\end{equation}
Here $x_{\rm ctr}$ is the midpoint of the two boundary insertions and $\rho$ is half of their separation. We also use $\hat{e}$ to denote the unit vector along the separation. Since $|x-x_{\rm ctr}|^2+|y|^2=\rho^2$,  the conformal worldvolume is a round $\mathrm{S}^4$. In the embedding space $\mathbb{R}^{1,11}=\mathbb{R}^{1,5}\oplus\mathbb{R}^6$, the associated Lorentzian six-planes decompose orthogonally as
\begin{equation}
W_1=L_{12}\oplus E_{12}\;,\qquad W_2=L_{34}\oplus E_{34}\;,
\end{equation}
where $L_{ij}\subset \mathbb{R}^{1,5}$ is the two-plane of the AdS geodesic and $E_{ij}\subset\mathbb R^6$ is the four-plane of the internal $\mathrm{S}^3$.

\subsection{AdS block}

Working in the embedding space $\mathbb R^{1,5}$ of Euclidean $\mathrm{AdS}_5$, we denote by $X_1$, $X_2$ the points of closest approach on the two geodesics. We also denote the unit tangent vectors at these points by $T_1$, $T_2$. We have $X_1\cdot X_2=-\cosh d_{\rm geo}$ and $X_1\cdot T_2=X_2\cdot T_1=0$ since the distance is extremized. Let us also write $T_1\cdot T_2=\cos\varphi$.

The four boundary points are given in embedding space by
\begin{equation}
p_1=X_1+T_1\;,\qquad p_2=X_1-T_1\;,\qquad
p_3=X_2+T_2\;,\qquad p_4=X_2-T_2\;.
\end{equation}
It is then easy to see that
\begin{equation}\label{S:AdSvalues}
\frac{2}{\sqrt U}=\cosh d_{\rm geo}-\cos\varphi\;,\qquad
2\sqrt{\frac VU}=\cosh d_{\rm geo}+\cos\varphi\;,
\end{equation}
which gives $\xi_+=\cosh d_{\rm geo}$ and $\xi_-=-\cos\varphi$
as mentioned below \eqref{xiEtaDef}. Choosing $\{X_1,T_1\}$ and $\{X_2,-T_2\}$ as bases for the two planes, we have $M_{\rm AdS}=\operatorname{diag}(-\xi_+,\xi_-)$.

\subsection{Internal block}

Let us first consider the two planes normal to the wrapped
three-spheres. These are simply the planes spanned by the
polarizations $t_1,t_2$ and $t_3,t_4$ respectively. For simplicity,
we take $t_1,t_2$ and $t_3,t_4$ to be complex conjugate pairs and
write
\begin{equation}
t_1=\frac{n_1+in_2}{\sqrt2}\;,\quad
t_2=\frac{n_1-in_2}{\sqrt2}\;,\quad
t_3=\frac{m_1+im_2}{\sqrt2}\;,\quad
t_4=\frac{m_1-im_2}{\sqrt2}\;,
\end{equation}
where $n_i$ and $m_i$ form orthonormal bases of the two planes.
We have $t_{12}=t_{34}=1$ and can further choose the phases of
$t_1$ and $t_3$ such that $t_{13}=t_{24}=\sqrt\sigma$ and
$t_{14}=t_{23}=\sqrt\tau$. It follows that
\begin{equation}\label{S:internalvalues}
n_1\cdot m_1=\sqrt\tau+\sqrt\sigma=\eta_+\;,\qquad
n_2\cdot m_2=\sqrt\tau-\sqrt\sigma=\eta_-\;,\qquad
n_1\cdot m_2=n_2\cdot m_1=0\;.
\end{equation}

The two planes spanned by $\{n_1,m_1\}$ and $\{n_2,m_2\}$ are mutually orthogonal. We can rotate $n_1$ by $\pi/2$ in the first plane. This gives a vector which is orthogonal to both $n_1$ and $n_2$ and hence belongs to $E_{12}$. Likewise, we can rotate $m_1$ to obtain a vector in $E_{34}$, while preserving their inner product. Repeating this construction in the second plane gives another pair of basis vectors. The remaining two directions are common to both
four-planes. Together with the AdS part, we thus obtain
$M=\operatorname{diag}(-\xi_+,\xi_-,\eta_+,\eta_-,1,1)$,
as used in \eqref{detCQ}.

Let $\mathcal E_i=(e_{i0},\ldots,e_{i5})$ be the $12\times6$ matrices whose columns are the orthonormal basis vectors of $W_1$, $W_2$ constructed above, with $e_{i0}$ timelike. We can now represent points on the two four-spheres by the null vectors
\begin{equation}\label{S:nullvectors}
P_1=\mathcal{E}_1\begin{pmatrix}1\\u\end{pmatrix}\;,\qquad
P_2=\mathcal{E}_2\begin{pmatrix}1\\v\end{pmatrix}\;,\qquad u,v\in \mathrm{S}^4\subset \mathbb{R}^5\;,
\end{equation}
where we have fixed the normalization $-e_{i0}\cdot P_i=1$.
Using $\Pi_i=\mathcal{E}_i\eta_{1,5}\mathcal{E}_i^TJ$ and writing
$S=\operatorname{diag}(\xi_-,\eta_+,\eta_-,1,1)$, we find
\begin{equation}\label{S:distances}
-P_1\cdot P_2=\xi_+-u^TSv\;,\quad
[(1-\Pi_2)P_1]^2=\xi_+^2-|S^Tu|^2\;,\quad
[(1-\Pi_1)P_2]^2=\xi_+^2-|Sv|^2\;.
\end{equation}

\section{Lifting to two four-spheres}

To derive \eqref{FqS3int}, we set $s=\xi_+^2-q$ in \eqref{Fq1dint} and make the substitution
\begin{equation}\label{S:substitutions}
x=\frac{1-w^2}{\xi_+^2-qw^2}\;,\qquad 0\leq w\leq 1\;.
\end{equation}
The Jacobian is
\begin{equation}
\frac{-dx}{\sqrt{1-\xi_+^2x}(1-qx)^{5/2}}
=\frac{2(\xi_+^2-qw^2)}{s^2}\,dw\;.
\end{equation}
Using the definitions in \eqref{d0d1pLambda} and
\eqref{defgellABGamma}, one finds
\begin{equation}\label{S:polyid}
\frac{d_0(\xi_+^2-qw^2)p(x)}{\Lambda(x)}
=sw^2+(1-w^2)\frac{A(1-w^2)+Bsw^2}{(\xi_+^2-1+\kappa)(1-w^2)+sw^2}\;,
\end{equation}
so that
\begin{equation}\label{S:Fsimple}
F(q)=\frac{1}{d_0s^2}\int_0^1(1-w^2)
\left[s+2\frac{A(1-w^2)+Bsw^2}{(\xi_+^2-1+\kappa)(1-w^2)+sw^2}\right]dw\;.
\end{equation}

For fixed $v$, take $e=Sv/\sqrt q$ and write
\begin{equation}\label{S:polar}
u=\zeta e+\sqrt{1-\zeta^2}\,n\;,
\qquad n\in {\rm S}^3,\qquad n\cdot e=0\;,
\end{equation}
so that $\delta=\xi_+-\sqrt q\,\zeta$. The normalized S$^4$ measure is
$d\mu(u)=\tfrac34(1-\zeta^2)d\zeta\,d\mu_{{\rm S}^3}(n)$.
The conformal change of polar coordinate is
\begin{equation}\label{S:mobius}
w=\frac{\zeta-\sqrt q/\xi_+}{1-\sqrt q\,\zeta/\xi_+}\;,\qquad
\widetilde u=we+\sqrt{1-w^2}\,n\;.
\end{equation}
The advantage of this change of variables is that we can absorb
the factor $1/\delta^4$ into the integration measure. Recalling that $s=\xi_+^2-q$, we have
\begin{equation}
\frac{dw}{d\zeta}=\frac{s}{\delta^2}\;,\qquad
1-w^2=\frac{s}{\delta^2}(1-\zeta^2)\;,
\end{equation}
and therefore
\begin{equation}\label{S:jacobian}
\frac{d\mu(u)}{\delta^4}=\frac{d\mu(\widetilde u)}{s^2}\;.
\end{equation}
Moreover, we can rewrite the two combinations appearing in
\eqref{Phi10def} as
\begin{equation}\label{S:gell}
g=q(1-\zeta^2)=\frac{q\delta^2}{s}(1-w^2)\;,\qquad
s-\xi_+\delta=\sqrt q\,\delta w\;.
\end{equation}
We now recognize the expression in square brackets in
\eqref{S:Fsimple} as $\mathcal K(\delta,s)$. Since the integrand
is even in $w$, we can extend the integration to $[-1,1]$ and obtain
\begin{equation}
F(q)=\frac{2}{3d_0s^2}\int_{\mathrm{S}^4}d\mu(\widetilde u)\,
\mathcal K(\delta,s)
=\frac{2}{3d_0}\int_{\mathrm{S}^4}d\mu(u)\,
\frac{\mathcal K(\delta,s)}{\delta^4}\;,
\end{equation}
which is \eqref{FqS3int}.
\end{document}